\documentclass[11pt,a4paper]{article}
\usepackage{amsmath,amssymb,amsthm,mathtools,needspace}
\usepackage[margin=24mm,top=24mm,bottom=24mm,headheight=15pt]{geometry}
\usepackage{enumitem}
\usepackage{float}
\usepackage{tikz}
\usetikzlibrary{arrows.meta,calc}
\definecolor{KZBlue}{HTML}{155ABD}
\definecolor{KZLightBlue}{HTML}{54A7F1}
\definecolor{clay}{HTML}{AD4E26}
\definecolor{lake}{HTML}{007A79}
\usepackage[unicode,colorlinks,linkcolor=KZBlue,citecolor=KZBlue,urlcolor=KZBlue,
 pdftitle={Resonant sl(2) KZ homology - Four filtrations and the submodule lattice}]{hyperref}
\hypersetup{bookmarksdepth=3}
\allowdisplaybreaks[2]
\numberwithin{equation}{section}
\newtheorem{main}{Theorem}

\newtheorem{lem}{Lemma}[section]
\newtheorem{prop}[lem]{Proposition}
\newtheorem{cor}[lem]{Corollary}
\newtheorem{defn}[lem]{Definition}
\theoremstyle{definition}

\newcommand{\C}{\mathbb C}
\newcommand{\Z}{\mathbb Z}
\newcommand{\Q}{\mathbb Q}
\newcommand{\R}{\mathbb R}
\newcommand{\PP}{\mathbb P}
\newcommand{\fg}{\mathfrak{sl}_2}
\newcommand{\GG}{\mathbf G}
\newcommand{\uu}{\mathfrak u}
\newcommand{\WW}{\mathcal W}
\newcommand{\EE}{\mathcal E}
\newcommand{\HH}{\mathcal H}
\newcommand{\LL}{\mathcal L}
\newcommand{\OO}{\mathcal O}
\newcommand{\one}{\mathbf 1}
\newcommand{\ii}{\mathrm i}
\newcommand{\dd}{\mathrm d}
\newcommand{\dl}{\dd\log}
\newcommand{\alt}{\mathrm{sgn}}
\newcommand{\wt}[1]{\langle #1\rangle}
\newcommand{\eps}{\varepsilon}
\newcommand{\arx}[1]{\href{https://arxiv.org/abs/#1}{arXiv:#1}}
\DeclareMathOperator{\Conf}{Conf}
\DeclareMathOperator{\Sing}{Sing}
\DeclareMathOperator{\End}{End}
\DeclareMathOperator{\Hom}{Hom}
\DeclareMathOperator{\rad}{rad}
\DeclareMathOperator{\im}{im}
\DeclareMathOperator{\pr}{pr}
\DeclareMathOperator{\Res}{Res}
\DeclareMathOperator{\Spec}{Spec}
\DeclareMathOperator{\Ad}{Ad}

\DeclareMathOperator{\Lie}{Lie}
\DeclareMathOperator{\Gr}{Gr}
\DeclareMathOperator{\Per}{Per}

\DeclareMathOperator{\GL}{GL}
\DeclareMathOperator{\Jac}{Jac}
\DeclareMathOperator{\Tr}{Tr}
\theoremstyle{remark}
\newtheorem*{remark}{Remark}

\newcommand{\cA}{\mathcal A}
\newcommand{\cF}{\mathcal F}
\newcommand{\cP}{\mathcal P}
\newcommand{\cC}{\mathcal C}
\newcommand{\cJ}{\mathcal J}
\DeclareMathOperator{\soc}{soc}
\DeclareMathOperator{\Span}{span}

\makeatletter
\def\ps@shorttitle{%
  \def\@oddhead{%
    \ifodd\value{page}
      \hfil{\small\scshape Resonant KZ homology}\hfil
      \llap{\normalfont\small\thepage}%
    \else
      \rlap{\normalfont\small\thepage}%
      \hfil{\small\scshape Xinxing Tang}\hfil
    \fi}
  \let\@evenhead\@oddhead
  \def\@oddfoot{}%
  \def\@evenfoot{}%
}
\makeatother
\newcommand{\grH}{\operatorname{gr}^{G}}
\tikzset{
 every node/.append style={text=black},
 every label/.append style={text=black},
 arr/.style={-{Stealth[length=2mm]},line width=.75pt,draw=KZBlue},
 markpt/.style={circle,fill=KZBlue,inner sep=1.65pt},
 varpt/.style={circle,fill=clay,inner sep=1.45pt}}
\newcommand{\kzfigure}{\centering\hypersetup{linkcolor=black,citecolor=black,urlcolor=black}}

\hypersetup{hidelinks}

\begin{document}
\thispagestyle{plain}
\begin{center}
{\LARGE\bfseries Resonant $\boldsymbol{\mathfrak{sl}_2}$ KZ homology\par}
\vspace{5pt}
{\large Four filtrations and the submodule lattice\par}
\vspace{14pt}
{\scshape Xinxing Tang\par}
\end{center}

\paragraph*{Abstract.}
In this paper, we study the alternating twisted homology associated with the $\fg$ KZ equations. Collisions of $m+1$ integration variables at a marked point of weight $m \in \Z_{\ge 0}$ give rise to a filtration by the number of simultaneous collisions.

For balanced integral weights and $1/\kappa \in \C \setminus \Q$, we prove that the collision filtration coincides, up to indexing, with the dual of the shifted Leray filtration and with the radical filtration. We obtain the same filtration from the lower central series of the unipotent radical of the algebraic monodromy group. For rational $1/\kappa$, we give sufficient arithmetic conditions for each of these equalities.

We describe the lattice of pure braid group submodules, classify these submodules up to isomorphism, and determine their indecomposable summands. For $1/\kappa \notin \Q$, we allow two or more weights to vary in $\C$ while keeping their sum fixed. We show that the submodule lattice is then finite for generic values of these weights.

\pdfbookmark[1]{Contents}{contents}
\begingroup
\small
\hypersetup{linkcolor=black}
\setlength{\parskip}{1.6pt}
\tableofcontents
\endgroup
\smallskip

\section{Introduction}\label{intro}

\subsection{Hypergeometric solutions and critical points}\label{background}

In 1984, Knizhnik and Zamolodchikov~\cite{KZ} derived differential equations for correlation functions in the Wess--Zumino--Witten model. Schechtman and Varchenko~\cite{SV} constructed solutions of the KZ equations as multidimensional hypergeometric integrals.

We study the monodromy of the integration cycles for $\mathfrak g=\mathfrak{sl}_2$. Let $e, f, h$ be its standard generators and $V_{m_i}$ the Verma module of highest weight $m_i$ with highest vector $v_{m_i}$. For $n \ge 1$, set
\[
V=\bigotimes_{i=1}^n V_{m_i}, \qquad
v=v_{m_1} \otimes \cdots \otimes v_{m_n}, \qquad B=\Conf_n(\C).
\]
The KZ equations for a locally defined $V$-valued function $I$ on $B$ are
\begin{equation}\label{KZ}
\kappa\,\dd I=\sum_{1 \le i<j \le n} \Omega_{ij}\,\dd\log(z_i-z_j)\,I, \qquad \Omega_{ij}=\tfrac12 h_ih_j+e_if_j+f_ie_j,~\kappa \in \C^\times.
\end{equation}

For $k \ge 1$, the $\mathfrak{sl}_2$ master function is
\begin{equation}\label{master}
\Psi_{k, n}(t, z)=\prod_{i<j} (z_i-z_j)^{m_i m_j/2}\prod_{u<v} (t_u-t_v)^2\prod_{u, i} (t_u-z_i)^{-m_i},
\end{equation}
where $t=(t_1, \ldots, t_k) \in X_z=\Conf_k(\C \setminus \{z_1, \ldots, z_n\})$, which is the fiber of
\[
\Conf_{k+n}(\C) \longrightarrow B, \qquad (t, z) \longmapsto z.
\]
Let $\EE$ be the rank-one local system of branches of $\Psi_{k, n}^{1/\kappa}$ and $\LL=\EE^\vee$. For an ordinary twisted $k$-cycle $\Gamma$ with coefficients in $\EE$, the weight form and the corresponding period are
\begin{equation}\label{Period}
\begin{aligned}
\omega(t, z) &=\prod_{u=1}^k\left(\sum_{i=1}^n\frac{f_i}{t_u-z_i}\right)v\,\dd t_1 \wedge \cdots \wedge \dd t_k,\\
\Per_z(\Gamma) &=\int_{\Gamma}\Psi_{k, n}^{1/\kappa}(t, z)\,\omega(t, z).
\end{aligned}
\end{equation}
Since $\omega$ is alternating in the $t_u$, only the alternating part of $[\Gamma]$ contributes. Set
\[
H=H_k(X_z, \EE)_{\alt}, \qquad T=H^k(X_z, \LL)_{\alt}, \qquad
|m|=\sum_{i=1}^n m_i.
\]
Under parallel transport of $\Gamma$, $\Per_z(\Gamma)$ solves \eqref{KZ} with values in
\[
\Sing_{|m|-2k}V=\ker e\, \cap V\wt{|m|-2k}, \quad\text{where }~
V\wt c=\{w \in V: hw=cw\}.
\]
The integration pairing identifies $H$ with $T^\vee$. For generic weights $m_1, \ldots, m_n$ and generic $\kappa$, the period map is an isomorphism as well~\cite{SV,DSV},
\begin{equation}\label{generic}
T^\vee \simeq H \xrightarrow [\ \Per_z\ ]{\ \sim \ }\Sing_{|m|-2k}V.
\end{equation}
The map
\begin{equation}\label{raising}
e\colon V\wt{|m|-2k} \longrightarrow V\wt{|m|-2k+2}
\end{equation}
is then surjective. Counting the monomials in $f_1, \ldots, f_n$ of degrees $k$ and $k-1$ gives
\[
\dim H=\binom{n+k-1}{k}-\binom{n+k-2}{k-1}=\binom{n+k-2}{k}.
\]
In this case $H^q(X_z, \LL)_{\alt}=0$ for $q \ne k$.

The same number occurs in the critical point problem for~\eqref{master}. The equations
\begin{equation}\label{Bethe}
\sum_{i=1}^n\frac{m_i}{t_u-z_i}
-\sum_{\substack{v=1\\v \ne u}}^k
\frac{2}{t_u-t_v}=0, \qquad u=1, \ldots, k,
\end{equation}
are the Bethe ansatz equations for the $\mathfrak{sl}_2$ Gaudin model. For generic $m_1, \ldots, m_n$ and $z_1, \ldots, z_n$, all critical points are nondegenerate and there are $\binom{n+k-2}{k}$ orbits of critical points under the action of $S_k$~\cite{SchV}.

Suppose now that $m_1, \ldots, m_n$ are nonnegative integers and $0 \leq |m|-k+1<k$. Set
\[
m_\infty=2k-2-|m|, \qquad z_\infty=\infty, \qquad
A=\{1, \ldots, n, \infty\}.
\]
Let $L_m$ be the irreducible quotient of the Verma module $V_m$. We denote by $w$ the multiplicity of $L_{m_\infty}$ in $L_{m_1} \otimes \cdots \otimes L_{m_n}$. Since $L_{m_\infty}$ is self-dual, we have
\[
U:=\left(\bigotimes_{a \in A} L_{m_a}\right)^{\fg}, \qquad
w=\dim U=\dim\Hom_{\fg}\left(L_{m_\infty}, \bigotimes_{i=1}^nL_{m_i}\right).
\]
For generic $z$, Scherbak and Varchenko~\cite{SchV} showed that, in symmetric coordinates, the critical set of~\eqref{master} consists of open subsets of $w$ distinct lines.

The same integer $w$ occurs in the computation of the alternating cohomology by Cohen and Varchenko~\cite{CV}. For generic $\kappa$, they obtained
\begin{equation}\label{CVdimension}
\dim H^{k-1}(X_z, \LL)_{\alt}=w, \qquad
\dim H^k(X_z, \LL)_{\alt}=\binom{n+k-2}{k}+w,
\end{equation}
and $H^q(X_z, \LL)_{\alt}=0$ for $q \ne k-1, k$. By~\cite{DSV}, the duals of the two cohomology groups in~\eqref{CVdimension} identify with $\operatorname{coker}e$ and $\ker e$ in~\eqref{raising}, respectively. Thus the drop in rank of $e$ accounts for the increase of $\dim H$ by $\dim U$.

Let
\[
\rho\colon P_n=\pi_1(B, z) \longrightarrow \GL(H)
\]
denote the monodromy representation (cf.~\cite{JK,LTV,Martel}). Since the finite pair operators $\Omega_{ij}$ commute with the diagonal $\fg$-action, the KZ equations~\eqref{KZ} also induce a $P_n$-action on $U$.

The dimension formula~\eqref{CVdimension} suggests the following questions.
\begin{itemize}[topsep=4pt, partopsep=4pt]
\setlength{\itemsep}{-1pt}
    \item How does $U$ occur as a $P_n$-subquotient of $H$, and with what multiplicity?
    \item How can we classify the $P_n$-submodules $N \subseteq H$ by inclusion and up to isomorphism?
\end{itemize}

\subsection{Resonance and the four filtrations}\label{results}

For Theorems~\ref{mainA}--\ref{mainD} below, we assume that
\begin{equation}\label{balance}
m_a \in \Z_{\ge0} \quad (a \in A), \qquad \sum_{a \in A} m_a=2k-2, \qquad w=\dim U>0.
\end{equation}
We call these weights \emph{balanced}. The occurrence of $L_{m_a}$ in the tensor product at the other marks implies $m_a\le 2k-2-m_a$, or $\ell_a:=m_a+1\le k$.

The weight $|m|-2k=-m_\infty-2$ in~\eqref{Period} is the shifted Weyl reflection of $m_\infty$. How does this reflection arise at a finite mark $z_i$? Put $t_j=z_i+\rho_i u_j$ for $1\le j\le s$, with the $u_j$ distinct and nonzero. Comparing
\[
\operatorname{ord}_{\rho_i=0}\Psi_{k,n}=2\binom{s}{2}-sm_i=s(s-\ell_i),\qquad ef_i^sv=s(\ell_i-s)f_i^{s-1}v,
\]
we see that at $s=\ell_i$ the order vanishes and $f_i^sv$ is singular of $h_i$-weight $-m_i-2$. At $\infty$, put $t_j=1/(\rho_\infty u_j)$. Then
\[
\operatorname{ord}_{\rho_\infty=0}\Psi_{k,n}=s|m|-2\binom{s}{2}-2s(k-s)=s(s-\ell_\infty).
\]
Thus $\ell_a$ variables can turn together about $z_a$ without changing the branch for any $\kappa\ne0$.

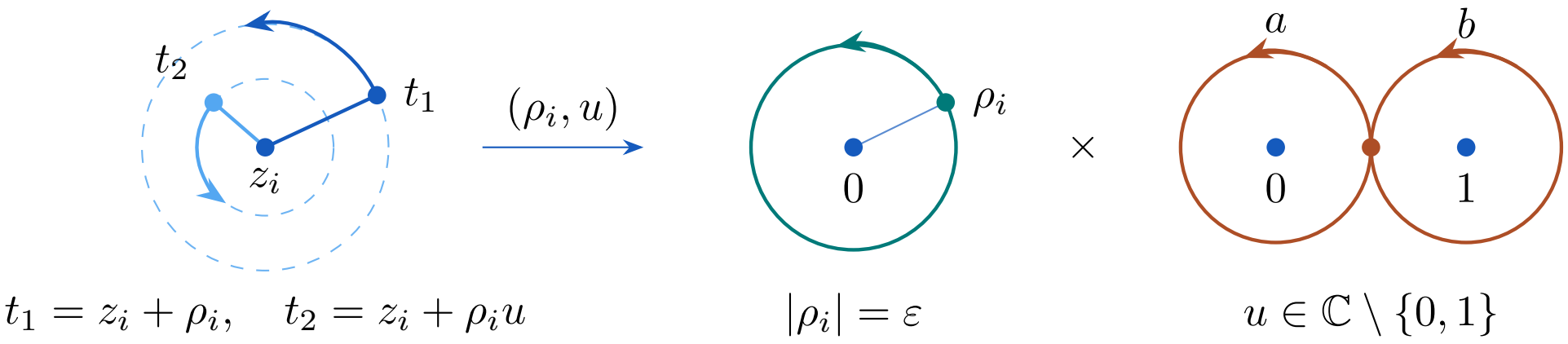
\begin{figure}[H]
\kzfigure
\begin{tikzpicture}[font=\small,>=Stealth,scale=.99,
  kzedge/.style={line width=.82pt},
  kzpt/.style={circle,inner sep=1.5pt,fill=KZBlue}]
 \begin{scope}[shift={(0,0)}]
  \draw[draw=KZLightBlue!85,dashed] (0,0) circle (1.01);
  \draw[draw=KZLightBlue!85,dashed] (0,0) circle (.56);
  \draw[kzedge,draw=KZBlue] (0,0)--(25:1.01);
  \draw[kzedge,draw=KZLightBlue] (0,0)--(139:.56);
  \draw[kzedge,draw=KZBlue,->] (25:1.01) arc (25:100:1.01);
  \draw[kzedge,draw=KZLightBlue,->] (139:.56) arc (139:235:.56);
  \node[kzpt] at (0,0) {};
  \node[inner sep=.35pt,fill=white] at (0,-.275) {$z_i$};
  \node[kzpt,label=right:$t_1$] at (25:1.01) {};
  \node[kzpt,fill=KZLightBlue,label=above left:$t_2$] at (139:.56) {};
  \node at (0,-1.37) {$t_1=z_i+\rho_i, \quad t_2=z_i+\rho_i u$};
 \end{scope}
 \draw[->,draw=KZBlue] (1.78,0)--node[above] {$(\rho_i, u)$} (3.10,0);
 \begin{scope}[shift={(4.82,0)}]
  \draw[kzedge,draw=lake] (0,0) circle (.84);
  \draw[kzedge,draw=lake,->] (43:.84) arc (43:100:.84);
  \draw[draw=KZBlue!70] (0,0)--(26:.84);
  \node[kzpt,label=below:$0$] at (0,0) {};
  \node[kzpt,fill=lake,label=right:$\rho_i$] at (26:.84) {};
  \node at (0,-1.37) {$|\rho_i|=\eps$};
 \end{scope}
 \node at (6.70,0) {$\times$};
 \begin{scope}[shift={(9.06,0)}]
  \draw[kzedge,draw=clay] (-.78,0) circle (.78);
  \draw[kzedge,draw=clay] (.78,0) circle (.78);
  \draw[kzedge,draw=clay,->] (-.78,0) ++(58:.78) arc (58:110:.78);
  \draw[kzedge,draw=clay,->] (.78,0) ++(58:.78) arc (58:110:.78);
  \node[kzpt,label=below:$0$] at (-.78,0) {};
  \node[kzpt,label=below:$1$] at (.78,0) {};
  \node[kzpt,fill=clay] at (0,0) {};
  \node at (-.78,1.02) {$a$};
  \node at (.78,1.02) {$b$};
  \node at (0,-1.37) {$u \in \C \setminus \{0, 1\}$};
 \end{scope}
\end{tikzpicture}
\caption{For fixed $u$ the two variables turn together about $z_i$.
The cycle in the $u$-plane is the Pochhammer contour $aba^{-1}b^{-1}$.}
\label{fig:introtube}
\end{figure}

For example, take $m_i=1$ and write $t_1=z_i+\rho_i$, $t_2=z_i+\rho_i u$. The factor of the master function involving only these two variables and $z_i$ is
\begin{equation}\label{firstpair}
\frac{(t_1-t_2)^2}{(t_1-z_i)(t_2-z_i)}=\frac{(1-u)^2}{u}.
\end{equation}
The circle in $\rho_i$ and a Pochhammer contour in $u$ give the two directions of integration in Figure~\ref{fig:introtube}.

In general, at $s=\ell_i$, only terms containing $f_i^{\ell_i}$ contribute to the normal residue of $\omega$ (see~\eqref{formshape}). For each of the remaining variables $t$, we have
\[
(t-z_i)^{-m_i}\prod_{j=1}^{\ell_i}(t-t_j)^2 \longrightarrow (t-z_i)^{2\ell_i-m_i}=(t-z_i)^{m_i+2}.
\]
The remaining integral has weight $-m_i-2$ at $z_i$. We recognize the singular vector and its weight in the embedding
\begin{equation}\label{bgg}
V_{-m_i-2} \hookrightarrow V_{m_i}, \qquad
v_{-m_i-2} \longmapsto f^{m_i+1}v_{m_i}.
\end{equation}

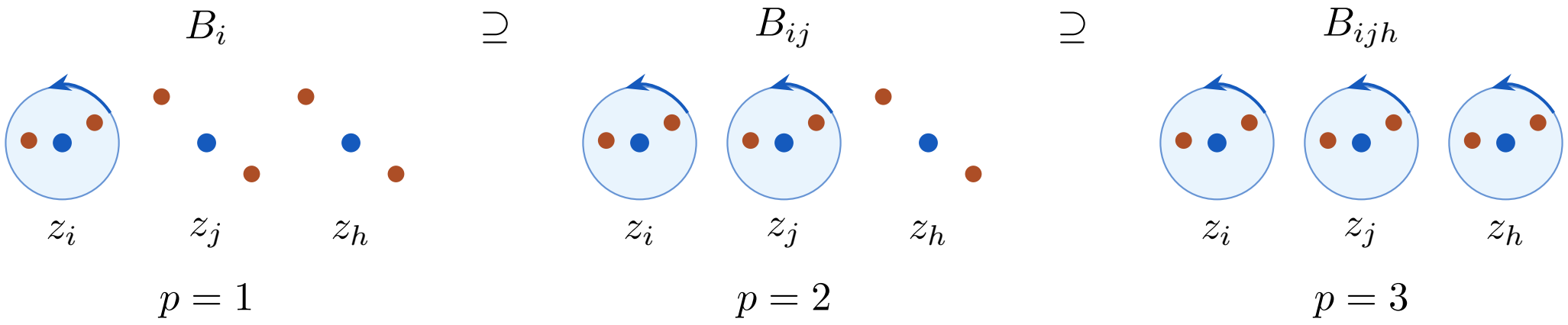
\begin{figure}[H]
\kzfigure
\begin{tikzpicture}[font=\small]
 \foreach \p/\labels/\shift in {1/i/0,2/ij/5,3/ijh/10}{
  \begin{scope}[xshift=\shift cm]
   \node at (0,1.00) {$B_{\labels}$};
   \foreach \r/\name/\off in {1/i/-1.25,2/j/0,3/h/1.25}{
    \begin{scope}[xshift=\off cm]
     \ifnum\r>\p
      \node[varpt] at (-.39,.40) {};
      \node[varpt] at (.39,-.27) {};
     \else
      \fill[KZLightBlue!13] (0,0) circle (.50);
      \draw[draw=KZBlue!65] (0,0) circle (.49);
      \draw[arr] (32:.49) arc (32:105:.49);
      \node[varpt] at (32:.33) {};
      \node[varpt] at (176:.29) {};
     \fi
     \node[markpt] at (0,0) {};
     \node at (0,-.78) {$z_{\name}$};
    \end{scope}}
   \node at (0,-1.37) {$p=\p$};
  \end{scope}}
 \foreach \x in {2.5,7.5} \node at (\x,1.00) {$\supseteq$};
\end{tikzpicture}
\caption{Successive tubes at three marks of weight one. Counting circles gives the index $p$ in $G_p$.}\label{fig:layers}
\end{figure}

For $I \subseteq A$, set $t_I=k-\sum_{a \in I} \ell_a$. If $t_I \ge 0$, we say that $I$ is \emph{admissible}. At each $z_a$, $a \in I$, take a separate group of $\ell_a$ variables. The other $t_I$ variables remain on the punctured curve. Over a twisted cycle on the collision stratum, take one normal circle for each $a \in I$. Let $B_I \subseteq H$ be the span of the alternating classes (Section~\ref{collision}). Adding a circle gives $B_{I \cup \{a\}} \subseteq B_I$ (Figure~\ref{fig:layers}). Set
\begin{equation}\label{introG}
G_p=\sum_{\substack{|I|=p\\t_I \ge 0}} B_I, \qquad
\grH_p=G_p/G_{p+1}, \qquad
Q_I=B_I\Big/\sum_{a \notin I} B_{I \cup \{a\}},
\end{equation}
with $B_\varnothing=H$ and $B_I=0$ for inadmissible $I$.

\noindent Parallel transport of the marked points preserves each $B_I$. For $1/\kappa \notin \Q$, Proposition~\ref{pieces} gives a first answer to our question about $U$,
\[
H=G_1, \qquad \grH_1=H/G_2 \simeq U^{\oplus n}.
\]
Meanwhile, there are three other filtrations on $H$.

\begin{itemize}[topsep=3pt, partopsep=3pt]
\setlength{\itemsep}{-1pt}
    \item For the open immersion $j:X_z \hookrightarrow \bar X$, let $W$ be the Leray filtration on $T=H^k(X_z, \LL)_{\alt}$ with the shift in~\eqref{leray}. We use its dual on $H$,
\[
W_{-d}H=(W_{d-1}T)^\perp.
\]
    Integration over $p$ normal circles computes a $p$-fold residue.

    \item As a representation of the pure braid group $P_n$, $H$ admits the radical filtration (Section~\ref{radical})
\[
H \supseteq \rad H \supseteq \rad^2 H \supseteq \cdots,
\]
    where $\rad H$ is the intersection of all maximal proper $P_n$-submodules of $H$.

    \item Let $R$ be the unipotent radical of the Zariski closure of the monodromy group in $\GL(H)$. Its lower central series
\[
\gamma_1R=R, \qquad
\gamma_{d+1}R=[R, \gamma_dR]
\]
    induces a filtration (Section~\ref{lower}) on $H$ by the subspaces
\[
(\gamma_dR-1)H=\Span_{\C}\{gv-v:g \in \gamma_dR,\ v \in H\}.
\]
\end{itemize}

Our first result concerns the case in which $q=\exp(2\pi\ii/\kappa)$ has infinite order.

\begin{main}\label{mainA}
Assume~\eqref{balance} and $1/\kappa \in \C \setminus \Q$. Then $G_1=W_{-k-1}H=H$ and
\begin{equation}\label{comparison}
G_{d+1}=W_{-k-d-1}H=\rad^dH=(\gamma_dR-1)H \qquad (d \ge 1).
\end{equation}
\end{main}

\begin{figure}[H]
\kzfigure
\begin{tikzpicture}[font=\small]
 \foreach \x/\p in {0/1,3/2,6/3,9/4}{
  \fill[KZLightBlue!13,rounded corners=3pt] (\x-1.23,.47) rectangle (\x+1.23,-2.61);
  \node[font=\small\bfseries] at (\x,.89) {$p=\p$};
  \node at (\x,0) {$G_{\p}$};
  \node at (\x,-.73) {$W_{-k-\p}H$};}
 \foreach \x in {1.5,4.5,7.5}
  \foreach \y in {0,-.73,-1.46,-2.19}
   \node at (\x,\y) {$\supseteq$};
 \foreach \y/\name in {0/Collisions,-.73/Dual Leray,-1.46/Module radical,-2.19/Lower central series}
  \node[anchor=east] at (-1.47,\y) {\name};
 \node at (0,-1.46) {$H$};
 \node at (3,-1.46) {$\rad H$};
 \node at (6,-1.46) {$\rad^2 H$};
 \node at (9,-1.46) {$\rad^3 H$};
 \node at (0,-2.19) {$H$};
 \node at (3,-2.19) {$(R-1)H$};
 \node at (6,-2.19) {$([R, R]-1)H$};
 \node at (9,-2.19) {$(\gamma_3R-1)H$};
\end{tikzpicture}
\caption{Under the hypotheses of Theorem~\ref{mainA}, the four entries in each column
are the same subspace of $H$.}\label{fig:four}
\end{figure}

If $1/\kappa \in \Q$, we write $1/\kappa=u/N$ in lowest terms, $N>0$. Then $q$ has order $N$, so a nonzero order $b$ of $\Psi_{k, n}$ can also give $q^b=1$. We exclude these extra resonances by requiring

\begin{equation*}\tag{G}\label{G}
b/\kappa \notin \Z \qquad\text{for all nonzero }b \in
\{s(s-1), s(s-\ell_a):1 \le s \le k,\ a \in A\}.
\end{equation*}
For $d \ge 1$, under~\eqref{G}, it is easy to prove
\[
(\gamma_dR-1)H \subseteq \rad^dH \subseteq G_{d+1}=W_{-k-d-1}H.
\]
To recover the inverse inclusions, we need to impose two more conditions.
\begin{itemize}[topsep=3pt, partopsep=3pt]
\setlength{\itemsep}{-1pt}
    \item For a meridian about $z_j=z_h$, the eigenvalues on $Q_I$ are proportional to $q^e$, with the same scalar for all $I$, where
\[
e \in E_I(jh) :=\Spec\left(\left.\Omega_{jh}-\frac{m_jm_h}{2}\right|_{Q_I}\right) \subseteq \Z
\]
by Lemma~\ref{pairweights}. Which residue eigenvalues can we recover from the meridian? Writing $[E]_N$ for reduction modulo $N$, we require
\begin{equation*}\tag{D}\label{D}
|[E(jh)]_N|=|E(jh)|, \qquad\text{where }~ E(jh):=\bigcup_{\substack{\varnothing \ne I \subseteq A\\t_I \ge 0}}E_I(jh) \qquad (j \ne h).
\end{equation*}
     \item For commutators we need to distinguish eigenvalues on $\Hom(Q_I, Q_K)$, where the exponents are differences $e_K-e_I$. Let
\[
\cP=\{I \subseteq A:|I|\ge2,\ t_I\ge0\},
\]
partially ordered by inclusion. For every $K \in \cP$ with $|K| \ge 3$ and every $i \in K$, we ask for distinct $j, h \in K \setminus \{i\}$ with $m_j \le m_h$ such that
\begin{equation*}\tag{B}\label{Bcond}
[E_K(jh)+m_j(m_h+1)]_N \cap \bigcup_{\substack{b \ne i\\t_{ib} \ge 0}}
[E_{ib}(jh)-E_i(jh)]_N=\varnothing.
\end{equation*}
\end{itemize}

\begin{main}\label{mainB}
Assume~\eqref{balance} and let $1/\kappa=u/N$ in lowest terms, with $N>0$.
\begin{itemize}
\setlength{\itemsep}{-1pt}
 \item[$(1)$] Under~\eqref{G},
\[
H=G_1, \qquad G_p=W_{-k-p}H, \qquad p \ge 1.
\]

 \item[$(2)$] Under~\eqref{G} and~\eqref{D},
\[
\rad G_p=G_{p+1}, \qquad p \ge 1.
\]

 \item[$(3)$] Under~\eqref{G},~\eqref{D} and~\eqref{Bcond},
\[
(\gamma_dR-1)H=G_{d+1}, \qquad d \ge 1.
\]
\end{itemize}
All three conditions hold if $N \ge k^2$.
\end{main}

\subsection{The submodule lattice and isomorphism classes}\label{introCD}

Assume~\eqref{balance} and, for rational $1/\kappa$, also~\eqref{G} and~\eqref{D}. We turn to the second question of Section~\ref{background}. By Theorems~\ref{mainA} and~\ref{mainB}, $G_2=\rad H$.

Let $D=\C^A/\C\one$, where $\one=(1, \ldots, 1)$, and let $v_a$ be the class of the $a$-th coordinate vector. By Proposition~\ref{pieces},
\begin{equation}\label{introhead}
\grH_1=H/G_2 \simeq U \otimes D, \qquad Q_a \simeq U_a=U \otimes \C v_a, \qquad
\grH_p \simeq \bigoplus_{I \in \cP,\,|I|=p} Q_I \quad (p\ge2),
\end{equation}
where $P_n$ acts trivially on $D$. By Proposition~\ref{mono}, $U$ and the $Q_I$ for $I \in \cP$ are pairwise nonisomorphic simple $P_n$-modules.

For each admissible pair $ij$, the radical of $\Span_\C \rho(P_n)$ induces, after projection onto $Q_{ij}$, the maps
\begin{equation}\label{introdiff}
H/G_2 \longrightarrow Q_{ij}, \qquad u \otimes [x] \longmapsto (x_i-x_j)Tu, \qquad T \in \Hom_\C(U, Q_{ij}),
\end{equation}
by Proposition~\ref{algebra}. Suppose $N$ maps onto $U \otimes L$ in $H/G_2$. If $Q_{ij}$ does not occur in $N$, then $x_i=x_j$ on $L$.

Let $\mathcal G$ have vertex set $A$ and edges $ij$ with $\ell_i+\ell_j \le k$. For an upper set $\cF \subseteq \cP$, delete the edges in $\cF$ to obtain $\mathcal G_{\cF}$. Put
\begin{equation}\label{KF}
K_{\cF}=\{[x] \in D:x\text{ is constant on each connected component of }\mathcal G_{\cF}\}.
\end{equation}

\begin{main}\label{mainC}
Under the above assumptions, there is a one-to-one correspondence
\[
\{\text{the $P_n$-submodules of $H$}\}\,\longleftrightarrow\,\{(\cF, L):L \subseteq K_{\cF}\}_{\cF\text{ is an upper set in }\cP}.
\]
The corresponding submodule $N=N(\cF, L)$ satisfies
\begin{equation}\label{pairs}
N \cap G_2=\sum_{I \in \cF} B_I, \qquad (N+G_2)/G_2=U \otimes L.
\end{equation}
For any $b \in A$ with $\ell_b$ minimal, the decomposition of $H$ into indecomposable $P_n$-modules is
\begin{equation}\label{KSintro}
H=\bigoplus_{C \in \pi_0(\mathcal G-b)} H_C, \qquad H_C=\sum_{i \in C} B_i, \qquad \End_{P_n}H_C=\C.
\end{equation}
\end{main}

\begin{figure}[H]
\kzfigure
\scalebox{0.9}
{\begin{tikzpicture}[font=\small]
 \foreach \p/\x in {1/0,2/5,3/10}{
  \begin{scope}[xshift=\x cm]
   \coordinate (c) at (0,0); \coordinate (i) at (0,1.05); \coordinate (j) at (-1.07,-.62); \coordinate (h) at (1.07,-.62); \ifnum\p<3 \draw[draw=KZBlue,thick] (j)--(c)--(h); \ifnum\p=1 \draw[draw=KZBlue,thick] (i)--(c); \else \draw[draw=clay,dashed] (i)--(c); \draw[draw=clay,thick] (-.10,.44)--(.10,.64) (-.10,.64)--(.10,.44); \fi \node[markpt,label=right:$1$] at (c) {}; \fi \node[markpt,label=above:$2$] at (i) {}; \node[markpt,label=left:$3$] at (j) {}; \node[markpt,label=right:$\infty$] at (h) {}; \ifnum\p=2 \node[varpt,inner sep=2pt] at (i) {};\fi
  \end{scope}}
 \node at (0,-1.21) {$\mathcal G$}; \node at (5,-1.21) {$\mathcal G_{\{12\}}$}; \node at (10,-1.21) {$\mathcal G-1$};
\end{tikzpicture}}
\caption{Deleting the edge $12$ gives $K_{\{12\}}=\C v_2$, while deleting the vertex $1$ gives $H=B_2 \oplus B_3 \oplus B_\infty$.}
\label{fig:deletions}
\end{figure}
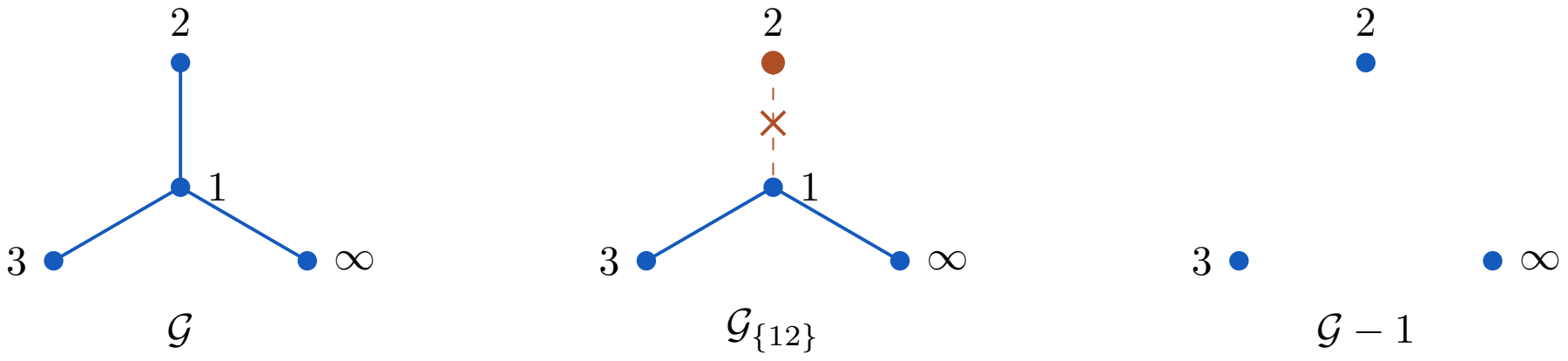

The correspondence also describes the inclusion relations,
\[
N(\cF, L) \subseteq N(\cF',L') \quad \Longleftrightarrow \quad \cF \subseteq \cF'\ \text{and}\ L \subseteq L'.
\]
Figure~\ref{fig:deletions} illustrates both assertions of Theorem~\ref{mainC} for $k=6$ and $(m_1, m_2, m_3, m_\infty)=(1, 3, 3, 3)$.

For fixed $\cF$, the subspaces $L \subseteq K_{\cF}$ of prescribed dimension form a Grassmannian. Which points of this Grassmannian give isomorphic $P_n$-modules?

For an upper set $\cF$, write
\[
b_{\cF}=\sum_{I \in \cF} \dim Q_I, \qquad d_{\cF}=\dim K_{\cF}, \qquad E_{\cF}=\{I \in \cF:|I|=2\}.
\]
The edge differences in~\eqref{introdiff} define a map
\begin{equation}\label{edgemap}
\partial_{\cF}\colon K_{\cF} \longrightarrow \C^{E_{\cF}}, \qquad
[x] \longmapsto (x_i-x_j)_{ij \in E_{\cF}}, \qquad i<j.
\end{equation}
Thus $\partial_{\cF}L$ records the differences along the edges in $\cF$, and $\ker\partial_{\cF}=K_\varnothing$. Let $\mathcal T$ be the set of connected components of the undirected Hasse diagram of $\cF$. Each $c=(c_T)_{T \in \mathcal T} \in (\C^\times)^{\mathcal T}$ multiplies the coordinates indexed by $T \cap E_{\cF}$ by $c_T$.

Denote by $\operatorname{Sub}_d(H)$ the reduced closed subvariety of $\operatorname{Gr}(d, H)$ parametrizing the $d$-dimensional $P_n$-submodules of $H$.

\begin{main}\label{mainD}
Under the hypotheses of Theorem~\ref{mainC}, the following hold.
\begin{enumerate}[label=\textup{(\arabic*)},itemsep=3pt,topsep=3pt]
\item The map
\begin{equation}\label{variety}
\coprod_{\substack{\cF\text{ upper in }\cP,\ 0 \le l \le d_{\cF}\\ b_{\cF}+wl=d}}
\operatorname{Gr}(l, K_{\cF}) \longrightarrow \operatorname{Sub}_d(H), \qquad L \longmapsto N(\cF, L),
\end{equation}
is an isomorphism of varieties.
\item A complete invariant of $N(\cF, L)$ up to $P_n$-isomorphism is
\begin{equation}\label{orbits}
\left(\cF,\ \dim(L \cap K_\varnothing),\ (\C^\times)^{\mathcal T} \cdot \partial_{\cF}L\right).
\end{equation}
\item Every indecomposable $P_n$-submodule $N$ of $H$ satisfies $\End_{P_n}N=\C$.
\end{enumerate}
\end{main}

\subsection{Partially integral weights}\label{introE}

What remains of Theorems~\ref{mainA}--\ref{mainD} if we drop integrality at some of the marks? The four filtrations still agree for generic weights. The multiplicity $n$ in~\eqref{introhead}, however, disappears. Each simple constituent of $H$ now occurs once.

Fix $1/\kappa \in \C \setminus \Q$ and write $A=J \sqcup F$, with $|F|\ge2$. For $j \in J$, fix $m_j \in \{0, \ldots, k-1\}$. The \emph{free weights} $(m_i)_{i \in F}$ vary in
\[
\mathcal M_F=\left\{(m_i)_{i \in F} \in \C^F:\sum_{i \in F} m_i=2k-2-\sum_{j \in J} m_j\right\}.
\]
Use~\eqref{introG} for $I \subseteq J$, with $B_\varnothing=H$. In contrast to~\eqref{introhead}, the quotient $Q_\varnothing=H/\sum_{j \in J} B_j$ may be nonzero. Define
\[
d_0=\begin{cases}
1,& |F|=2\ \text{and }\displaystyle\sum_{j \in J} m_j<k,\\
0,&\text{otherwise},
\end{cases} \qquad \cP_J=\{I \subseteq J:t_I\ge0,\ |I| \ge d_0\}.
\]

\begin{main}\label{mainE}
Outside a countable union of proper complex analytic subsets of $\mathcal M_F$, the following assertions hold.
\begin{itemize}[topsep=3pt, partopsep=3pt]
\setlength{\itemsep}{1pt}
\item[$(1)$] The boundary divisors with zero residue correspond to the collisions of $\ell_j$ variables at $z_j$, $j \in J$. Moreover, $H=G_{d_0}$ and
\[
W_{-k-p}H=G_p, \qquad \bigoplus_{I \in \cP_J,\,|I|=p} Q_I \xrightarrow {\sim}\grH_p \qquad (p\ge0).
\]
\item[$(2)$] The $Q_I$ for $I \in \cP_J$ are simple and pairwise nonisomorphic. We have a lattice isomorphism
\[
\{\text{upper sets in }\cP_J\} \xrightarrow {\sim}\{P_n\text{-submodules of }H\}, \qquad
\cF \longmapsto \sum_{I \in \cF} B_I.
\]
If $d_0=0$, then $H$ is indecomposable. If $d_0=1$, its indecomposable summands are $\sum_{j \in C} B_j$, one for each connected component $C$ of the graph of admissible pairs on $J$, including isolated vertices.
\item[$(3)$] For $d\ge1$,
\begin{equation}\label{freecomparison}
G_{d_0+d}=W_{-k-d_0-d}H=\rad^dH=(\gamma_dR-1)H.
\end{equation}
\end{itemize}
\end{main}

In particular, the pairs $(\cF, L)$ in Theorem~\ref{mainC} are replaced by upper sets $\cF \subseteq \cP_J$. The resulting submodule lattice is finite.

\medskip
\noindent\textbf{Organization.} In Section~\ref{four}, we prove Theorems~\ref{mainA} and~\ref{mainB} by comparing the four filtrations. In Section~\ref{proofC}, we compute the monodromy algebra and prove Theorems~\ref{mainC} and~\ref{mainD}. In Section~\ref{partialsec}, we treat partially integral weights (Theorem~\ref{mainE}).

\section*{Acknowledgments}

The author thanks Nicolai Reshetikhin for many helpful discussions on the KZ equations and their monodromy representations. Part of the work was written when she visited the Department of Mathematical Sciences, University of Copenhagen, and she is grateful for the hospitality and arrangements during her visit.

This work was supported by NSFC Youth Project No.~12501079, BNSFC Youth Project No.~1254041 and BNSFC No.~JR25001.

\medskip
\section{Four filtrations and the proofs of Theorems A and B}\label{four}

Throughout this section, we assume~\eqref{balance} and~\eqref{G}. We first identify the collision filtration with the dual of the shifted Leray filtration. To compare them with the other two filtrations, we study the extensions between consecutive graded pieces.

\subsection{The collision filtration}\label{collision}

\subsubsection{Open strata and tubes}

Fix $z \in B$ and recall that
\[
X_z=\Conf_k(\C \setminus \{z_1, \ldots, z_n\})=\Conf_k\bigl(\PP^1 \setminus \{z_a:a \in A\}\bigr)
\]
is the complement in $(\PP^1)^k$ of the divisors $t_i=t_j$ and $t_i=z_a$. By~\cite{STV}, the dense edges of this arrangement are the loci where $s \ge 2$ variables coincide at a free point or $s \ge 1$ variables coincide at a prescribed mark $z_a$. Blowing up the proper transforms of the dense edges of codimension at least two in order of increasing dimension gives the minimal wonderful compactification $\bar X$ of $X_z$~\cite{DCP,FSV}. The boundary $\Delta=\bar X \setminus X_z$ is a simple normal crossing divisor with one irreducible component for each dense edge. The orders of $\Psi_{k, n}$ along the two types of components are, respectively,
\[
s(s-1), \qquad s(s-\ell_a),
\]
where the second formula also holds at $\infty$ by Section~\ref{results}.

Let $\gamma$ be a small positively oriented normal circle around a component of $\Delta$ along which $\Psi_{k, n}$ has order $b$. Analytic continuation along $\gamma$ multiplies a branch $\sigma$ of $\Psi_{k, n}^{1/\kappa}$ by $q^b$.
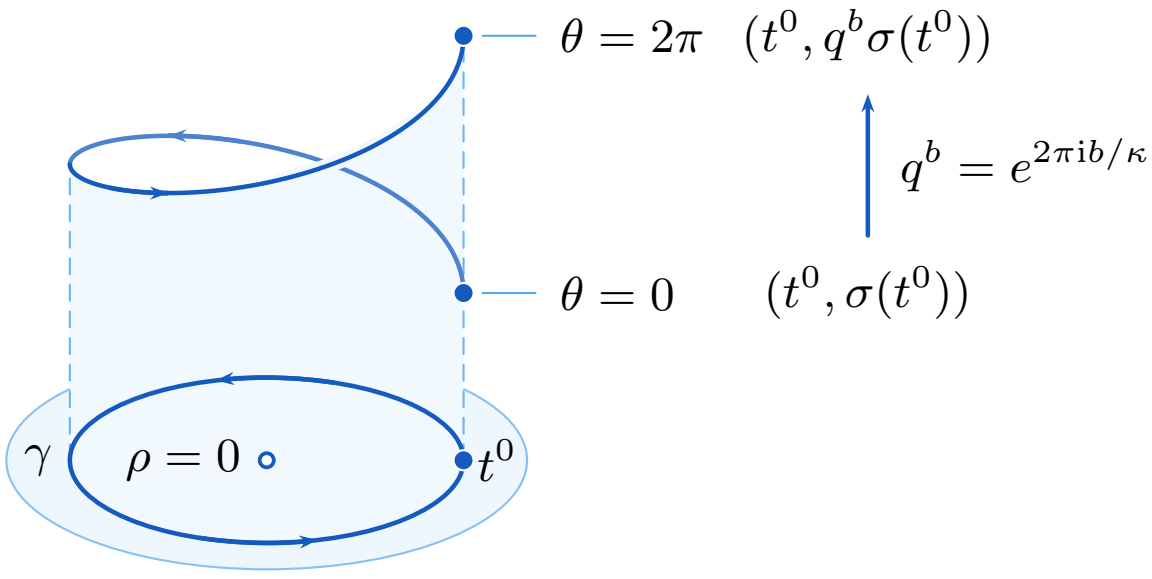
\begin{figure}[H]
\centering
\begin{tikzpicture}[scale=.70,font=\footnotesize,text=black,line cap=round,line join=round,
curve/.style={draw=KZBlue,line width=.85pt},
go/.style={-{Stealth[length=1.2mm,width=0.85mm]}}]
\providecolor{KZBlue}{HTML}{155ABD}
\providecolor{KZLightBlue}{HTML}{54A7F1}
\def\lift#1{plot[smooth,variable=\t,domain=#1,samples=55] ({1.86*cos(\t)},{1.58+.78*sin(\t)+2.43*\t/360})}
\coordinate (P) at (1.86,0);
\coordinate (S) at (1.86,1.58);
\coordinate (E) at (1.86,4.01);

% Normal circle
\draw[fill=KZLightBlue!10,draw=KZLightBlue!70] (0,0) ellipse (2.46 and 1.03);
\fill[KZLightBlue!8] (P) arc (0:-180:1.86 and .78) -- plot[smooth,variable=\t,domain=180:360,samples=55] ({1.86*cos(\t)},{1.58+.78*sin(\t)+2.43*\t/360}) -- cycle;
\draw[KZLightBlue!85,densely dashed] (-1.86,0)--(-1.86,2.795) (P)--(E);
\draw[curve] (0,0) ellipse (1.86 and .78);
\foreach \a in {70,250}{\draw[curve,go] (\a:1.86 and .78) arc (\a:{\a+35}:1.86 and .78);}
\draw[draw=KZBlue,fill=white,line width=.7pt] (0,0) circle (1.9pt);
\node[left=1pt] at (0,0) {$\rho=0$};
\node at (-2.16,0) {$\gamma$};
\node at (2.18,0) {$t^0$};

% Analytic continuation
\draw[curve,draw=KZBlue!76] \lift{0:180};
\draw[curve,draw=KZBlue!76,go] \lift{98:120};
\draw[KZLightBlue!8,line width=2.8pt] \lift{274:316};
\draw[curve] \lift{180:360};
\draw[curve,go] \lift{217:240};
\foreach \v in {P,S,E}{\filldraw[fill=KZBlue,draw=white] (\v) circle (2.7pt);}

% Monodromy
\foreach \v in {S,E}{\draw[KZLightBlue] (2.04,0 |- \v)--(2.54,0 |- \v);}
\node[anchor=west] at (2.58,0 |- S) {$\theta=0$};
\node[anchor=west] at (2.58,0 |- E) {$\theta=2\pi$};
\node (start) at (5.68,0 |- S) {$(t^0, \sigma(t^0))$};
\node (finish) at (5.68,0 |- E) {$(t^0, q^b\sigma(t^0))$};
\draw[curve,go,shorten <=2pt,shorten >=2pt] (start)--node[right=2pt] {$q^b=e^{2\pi\mathrm{i}b/\kappa}$} (finish);
\end{tikzpicture}
\caption{Analytic continuation along the circle $\gamma$.}
\label{fig:normal-circle}
\end{figure}

Thus, with $t^0$ the base point of $\gamma$, the twisted boundary is
\[
\partial(\gamma, \sigma)=(q^b-1)(t^0, \sigma(t^0)).
\]

By~\eqref{G}, this vanishes precisely when $b=0$, that is, when $\ell_a$ variables collide at some mark $z_a$. Denote by $\Delta_0$ the union of these components and by $\Delta_*$ the union of the remaining ones. Since $\LL$ has trivial monodromy around each component of $\Delta_0$, it extends to a local system $\overline{\LL}$ on $\bar X \setminus \Delta_*$.

Fix $I \subseteq A$ with $|I|=p$. Let $C=(C_a)_{a \in I}$ range over families of pairwise disjoint subsets of $\{1, \ldots, k\}$ with $|C_a|=\ell_a$. Such a family exists precisely when $I$ is admissible. For each $a \in I$, write
\[
\mathcal T_a=\{t_i:i \in C_a\}
\]
and denote by $\Delta_{a, C_a}$ the component of $\Delta_0$ along which the variables in $\mathcal T_a$ collide at $z_a$. We call the remaining $t_I$ variables the \emph{outside variables}.

Define
\[
D_{I, C}^\circ=\left(\bigcap_{a \in I} \Delta_{a, C_a}\right) \setminus \bigcup_{\Delta'} \Delta', \qquad D_I^\circ=\coprod_C D_{I, C}^\circ,
\]
where the union is over all boundary components other than $\Delta_{a, C_a}$, $a \in I$. Note that $D_I^\circ \neq \varnothing$ exactly when $t_I \ge 0$. Set $\LL_I=\overline{\LL}|_{D_I^\circ}$ and $\EE_I=\LL_I^\vee$.

Write $x_a(t)=t-z_a$ at a finite mark and $x_\infty(t)=1/t$. For $C_a=\{i_0, \ldots, i_{m_a}\}$, set
\[
\rho_a=x_a(t_{i_0}), \qquad u_j=\frac{x_a(t_{i_j})}{x_a(t_{i_0})}, \qquad j=1, \ldots, m_a.
\]
Then $x_a(t_{i_j})=\rho_a u_j$ with $u_0=1$. The outside variables and ratios $\{u_j\}_{j=1}^{m_a}$ for each $a \in I$ give
\begin{equation}\label{factor}
D_{I, C}^\circ \simeq
\Conf_{t_I}(\PP^1 \setminus \{z_a:a \in A\}) \times \prod_{a \in I} Y_a, \qquad
Y_a=\Conf_{m_a}(\C \setminus \{0, 1\}).
\end{equation}
Here $\Conf_0$ is a point. In particular,
\[
\dim D_{I, C}^\circ=t_I+\sum_{a \in I} m_a=k-p.
\]
Up to a constant, the factor of the branch on $Y_a$ is
\[
\left(\prod_{\nu=1}^{m_a}u_\nu^{-m_a}(1-u_\nu)^2\prod_{\mu<\nu} (u_\mu-u_\nu)^2\right)^{1/\kappa}.
\]
For an outside variable $t$ and $a \in I$, the exponent of $t-z_a$ at $\rho_a=0$ is
\[
\operatorname{ord}_{t=z_a}\left((t-z_a)^{-m_a}\prod_{s \in \mathcal T_a} (t-s)^2\Big|_{\rho_a=0}\right)=-m_a+2\ell_a=m_a+2.
\]
Here $z_a$ is finite. With $x_\infty=1/t$ the rule is the same, i.e.,
\begin{equation}\label{reflect}
m_a^I=\begin{cases}
-m_a-2 &\text{if }a \in I,\\
m_a &\text{otherwise},
\end{cases} \qquad
\sum_{a \in A} m_a^I=2t_I-2.
\end{equation}

Write $I=\{a_1<\dots<a_p\}$ ($\infty$ last). For $a\in I$, denote the circle $\rho_a=\eps_a e^{\ii\theta_a}$, $0\le\theta_a\le2\pi$, by $\gamma_a$. Keeping the ratios fixed, we get from Figure~\ref{fig:normal-circle}
\[
\partial(\gamma_a,\sigma)=(q^{\ell_a(\ell_a-1-m_a)}-1)(t^0,\sigma(t^0))=0.
\]
The coefficient of a simplex $\Gamma$ on $D_{I,C}^\circ$ thus pulls back to the following oriented product
\[
\mathrm{tube}_I(\Gamma)=\gamma_{a_1}\times\cdots\times\gamma_{a_p}\times\Gamma,\qquad
\partial\,\mathrm{tube}_I=(-1)^p\mathrm{tube}_I\,\partial.
\]
Choose the normal circle bundles $S_k$-equivariantly, with radii small on the support of the chain. Permutations fix the standard frame of the coefficient line. Taking the alternating part gives
\begin{equation}\label{BI}
B_I=\mathrm{tube}_I\bigl(H_{k-p}(D_I^\circ, \EE_I)_{\alt}\bigr) \subseteq H.
\end{equation}
One may work on a single face and alternate over its translates, since the set of faces is
\[
S_k\Big/\Bigl(S_{t_I} \times \prod_{a \in I} S_{\ell_a}\Bigr).
\]
For $a \notin I$, taking the circle at $a$ first gives a cycle on $D_I^\circ$. Thus $B_{I+a} \subseteq B_I$, where $I+a=I \cup \{a\}$. It follows from~\eqref{introG} that
\begin{equation}\label{Gp}
H=G_0 \supseteq G_1 \supseteq G_2 \supseteq \cdots, \qquad
\bigoplus_{|I|=p} Q_I \twoheadrightarrow \grH_p.
\end{equation}
All maps commute with transport of the marks.

For a logarithmic form $\eta$, let $\Res_I\eta$ be the coefficient of $\dl\rho_{a_1} \wedge \cdots \wedge \dl\rho_{a_p}$ on the left, restricted to $D_I^\circ$. Multiplying $\rho_a$ by a unit changes $\dl\rho_a$ by a regular form. We have $\Res_I \nabla=(-1)^p\nabla_I\Res_I$, and integration over the normal circles on \v Cech--de Rham representatives gives
\begin{equation}\label{tube}
\langle\mathrm{tube}_I(\Gamma), [\eta]\rangle=(2\pi\ii)^p\langle\Gamma, [\Res_I\eta]\rangle.
\end{equation}
\subsubsection{Periods of the tube spaces}\label{periodsec}

To treat all marked points on the same footing, we include the Verma module at $\infty$ and set
\[
M=\bigotimes_{a \in A} V_{m_a}, \qquad v=\bigotimes_{a \in A} v_{m_a}.
\]
The highest weight of $M$ is $\sum_{a \in A} m_a=2k-2$. Write
\[
M[d]=M\wt{2k-2-2d}, \qquad \Sing_c M=M\wt{c} \cap \ker e.
\]
For example, $M[k-1]=M\wt0$ and $M[k]=M\wt{-2}$, and $efu=feu$ for $u \in M\wt0$. Multiplication by $f$ is injective in the PBW realization $M=\C[f_a:a \in A]v$. Hence
\begin{equation}\label{sym}
\HH :=\Sing_{-2}M/(\Sing_{-2}M \cap fM\wt0)=\Sing_{-2}M/f\Sing_0M.
\end{equation}

\begin{prop}\label{model}
The period map~\eqref{Period} induces an isomorphism
\[
H \xrightarrow {\ \sim \ } \HH, \qquad [\Gamma] \longmapsto [\Per_z(\Gamma) \otimes v_{m_\infty}].
\]
\end{prop}

\begin{proof}
Recall that $V=\bigotimes_{i=1}^n V_{m_i}$ and write $V[d]=V\wt{|m|-2d}$. By~\eqref{G}, no dense edge has a positive integral residue. Hence the Aomoto complex computes $H^\bullet(X_z, \LL)$ by~\cite[Proposition~5.1 and Theorem~5.3]{STV}. Its alternating part is isomorphic to the two-term complex
\begin{equation}\label{aomoto}
(V[k-1])^\vee \xrightarrow {\,e^\vee\,}(V[k])^\vee
\end{equation}
in degrees $k-1$ and $k$ by~\cite[Lemmas~7.2 and~7.3]{FSV}. In particular, the dimension formulas~\eqref{CVdimension} follow from~\cite[Theorem~3.1(1)]{CV}.

Under this identification, the forms corresponding to the dual PBW basis of $(V[k])^\vee$ are the coefficients of $\omega$ up to a common nonzero scalar. Dualizing~\eqref{aomoto} in degree $k$ gives the period isomorphism
\[
\Per_z\colon H \xrightarrow {\sim} \ker(e\colon V[k] \to V[k-1])=\Sing_{-m_\infty-2}V,
\]
which intertwines parallel transport with the KZ connection by~\cite[Theorem~2.5]{DSV}.

In the PBW realization of $M$, divide $s \in \Sing_{-2}M$ by $f=f_\infty+\sum_{i=1}^n f_i$ with respect to $f_\infty$. Writing
\[
s=s_0 \otimes v_{m_\infty}+fu, \qquad s_0 \in V[k], \quad u \in M\wt0,
\]
we obtain $es_0 \otimes v_{m_\infty}=-feu$. Substituting $f_\infty=-\sum_{i=1}^n f_i$ gives $es_0=0$. By~\eqref{sym}, the remainder map $[s] \mapsto s_0$ is inverse to
\[
\Sing_{-m_\infty-2}V \longrightarrow \HH, \qquad s_0 \longmapsto [s_0 \otimes v_{m_\infty}].\qedhere
\]
\end{proof}

\smallskip
For each variable in~\eqref{Period}, the one-form $\sum_{i=1}^n f_i\,\dd t/(t-z_i)$ has residue $f_a$ at a finite mark $z_a$ and $-\sum_{i=1}^n f_i \equiv f_\infty\pmod f$ at $\infty$. Write $x_j=x_a(t_{i_j})=\rho_a u_j$, $u_0=1$. The Jacobian $\rho_a^{m_a}$ cancels all but a simple pole, and this pole occurs only when all $\ell_a$ factors contribute their polar terms,
\begin{equation}\label{formshape}
\bigwedge_{j=0}^{m_a}\frac{f_a\,\dd x_j}{x_j}=f_a^{\ell_a} \dl\rho_a \wedge \underbrace{\dl u_1 \wedge \cdots \wedge \dl u_{m_a}}_{\theta_a}.
\end{equation}
For the simultaneous collisions at $I$, set
\[
g_I=\prod_{a \in I} f_a^{\ell_a}, \qquad M_{\supset I}=g_IM, \qquad M_{\ge p}=\sum_{|I|=p} M_{\supset I}.
\]
\begin{prop}\label{tubemodel}
Under the isomorphism of Proposition~\ref{model}, we have
\[
B_I=\im(\Sing_{-2}M \cap M_{\supset I} \to \HH), \qquad G_p=\im(\Sing_{-2}M \cap M_{\ge p} \to \HH).
\]
\end{prop}

\begin{proof}
For $t_I \ge 0$, let $\omega^I$ be the weight form of the $t_I$ outside variables with weights~\eqref{reflect}. By~\eqref{bgg}, the map
\[
\iota_I\colon M^I :=\bigotimes_{a \in A} V_{m_a^I} \xrightarrow {\sim} M_{\supset I}, \qquad \bigotimes_{a \in A} v_{m_a^I} \longmapsto g_Iv
\]
is an $\fg$-isomorphism. On each component of~\eqref{factor}, formula~\eqref{formshape} gives
\[
\Res_I(\omega \otimes v_{m_\infty}) \equiv \pm\left(\bigwedge_{a \in I}\theta_a\right) \wedge \iota_I(\omega^I \otimes v_{m_\infty^I})\pmod{fM\wt0}.
\]
For finite marks, see also~\cite[Lemmas~7.5 and~7.6]{FSV}. To apply~\eqref{aomoto} to~\eqref{factor}, only the new orders need checking. On $Y_a$, these are $s(s-\ell_a)$ at $0, \infty$ and $s(s+1)$ at $1$, with $s+1 \le \ell_a \le k$. For the $t_I$ outside variables we have, at each reflected mark,
\[
s(s+\ell_a)=r(r-\ell_a),\qquad r=s+\ell_a\le t_I+\ell_a\le k.
\]
These orders are all covered by~\eqref{G}.

By~\cite[Lemma~7.4]{FSV}, the $S_{\ell_a}$-alternating Orlik--Solomon complex of $Y_a$ consists of the line $\C\theta_a$ in degree $m_a$. In particular, $\theta_a$ has a nonzero period. This includes $m_a=0$, when $Y_a$ is a point and $\theta_a=1$.

As $\sum_{a\in A}m_a^I=2t_I-2$ by~\eqref{reflect}, Proposition~\ref{model} and its proof give the outside period space
\[
\Sing_{-2}M^I/f\Sing_0M^I,
\]
which for $t_I=0$ reduces to the highest weight line. By the K\"unneth formula and~\eqref{tube}, the tube periods span the image of this quotient under the map induced by $\iota_I$. Since $\iota_I$ is an $\fg$-module embedding, we obtain
\[
B_I=\im(\Sing_{-2}M \cap M_{\supset I} \to \HH).
\]
For $t_I<0$, both sides vanish since $\deg g_I>k$.

For a PBW monomial $\prod_{a \in A} f_a^{d_a}v$, call $I(\boldsymbol d)=\{a \in A:d_a \ge \ell_a\}$ its \emph{exact label} and $|I(\boldsymbol d)|$ its \emph{depth}. In
\begin{equation}\label{ef}
e_af_a^rv_{m_a}=r(\ell_a-r)f_a^{r-1}v_{m_a} \qquad (r \ge 1)
\end{equation}
the coefficient vanishes at $r=\ell_a$, so $e$ preserves each exact label. Splitting a singular vector in $M_{\ge p}$ by exact labels therefore gives
\[
\Sing_{-2}M \cap M_{\ge p}=\sum_{|I|=p} (\Sing_{-2}M \cap M_{\supset I}).\qedhere
\]
\end{proof}

\subsubsection{The first quotient and the higher quotients}\label{tubequotients}

By~\eqref{bgg}, the monomials of exact label $I$ give a basis of
\[
T_I :=M_{\supset I}\Big/\sum_{a \notin I} M_{\supset I+a} \simeq \bigotimes_{a \in I} V_{-m_a-2} \otimes \bigotimes_{a \notin I} L_{m_a}.
\]
Identifying $T_I$ with their span in $M$, we have the $e$-stable vector space decompositions
\[
M=\bigoplus_{I \subseteq A} T_I, \qquad M_{\supset I}=\bigoplus_{J \supseteq I} T_J, \qquad M_{\ge p}=\bigoplus_{|J| \ge p} T_J.
\]
Write $y_I=\pr_I y$ for the component of $y \in M$ in $T_I$ and $f_{T_I}$ for the action of $f$ on the quotient $T_I$. Multiplication by $f_a$ adds $a$ to the label precisely when $d_a=m_a$. Hence
\begin{equation}\label{triangularF}
(fy)_I=f_{T_I}y_I+\sum_{a \in I} \pr_I(f_a y_{I \setminus \{a\}}).
\end{equation}
If $I \ne \varnothing$, then $f_{T_I}$ is injective since it is monic in $f_i$ for any $i \in I$.

\begin{prop}\label{pieces}
We have $H=G_1$, and for every nonempty admissible $I \subseteq A$, $b \in I$,
\begin{align}
Q_I & \simeq \Sing_{m_b}\left(\bigotimes_{a \in I \setminus \{b\}}V_{-m_a-2} \otimes \bigotimes_{a \notin I} L_{m_a}\right), \label{QI}\\
\dim Q_I &=[x^{t_I}](1-x)^{2-|I|}\prod_{a \notin I} (1+x+\cdots+x^{m_a})>0.\label{dimQ}
\end{align}
In particular, for $I=\{i\}$, the Clebsch--Gordan rule gives
\[
Q_i :=Q_{\{i\}} \simeq \Sing_{m_i}\left(\bigotimes_{a \ne i} L_{m_a}\right) \simeq U.
\]
Under these identifications,
\begin{equation}\label{graded}
\ker\left(\bigoplus_{|I|=p} Q_I \longrightarrow \grH_p\right)=
\begin{cases}
\{(u, \ldots, u):u \in U\},& p=1,\\
0,& p \ge 2.
\end{cases}
\end{equation}
\end{prop}

\begin{proof}
The finite-dimensional module $M/M_{\ge 1}=T_\varnothing$ has no singular vector of weight $-2$. Thus $\Sing_{-2}M \subseteq M_{\ge 1}$ and $H=G_1$ by Proposition~\ref{tubemodel}.

Take $\varnothing \ne I$ with $t_I\ge0$. Since $\gcd(g_I, f)=1$ in $\C[f_a:a \in A]$, we have
\begin{equation}\label{divisibility}
f\Sing_0M \cap M_{\supset I}=f\Sing_0(M_{\supset I}).
\end{equation}
The $e$-stable splitting above gives $\pr_I(\Sing_c M_{\supset I})=\Sing_c T_I$. Applying $\pr_I$ to~\eqref{divisibility} and using~\eqref{triangularF}, we obtain
\begin{equation}\label{exactblock}
Q_I \simeq \frac{\Sing_{-2} M_{\supset I}}{f\Sing_0 M_{\supset I}+\sum_{a \notin I} \Sing_{-2}M_{\supset I+a}} \simeq \frac{\Sing_{-2}T_I}{f_{T_I}\Sing_0 T_I}.
\end{equation}
For $b \in I$, division by $f_{T_I}$ in $f_b$ as in Proposition~\ref{model} gives~\eqref{QI}.

On the factor at $b$, the coefficients in
\[
e_bf_b^{r+1}v_{-m_b-2}=-(r+1)(m_b+r+2)f_b^rv_{-m_b-2}
\]
never vanish. Solving $e\xi=\eta$ in increasing powers of $f_b$ proves surjectivity of $e$ on $T_I$. By~\eqref{exactblock} and injectivity of $f_{T_I}$,
\[
\dim Q_I=\dim T_I\wt{-2}-2 \dim T_I\wt0+\dim T_I\wt2.
\]
The three dimensions count monomials of degrees $t_I, t_I-1, t_I-2$ in $T_I$, giving~\eqref{dimQ}. For $|I|=2$, the product in~\eqref{dimQ} has degree $k+t_I$, and for $|I|>2$, $(1-x)^{2-|I|}$ has positive coefficients in every degree.

For $I=\{i\}$, the Clebsch--Gordan isomorphism in~\eqref{QI} is
\[
U=\Sing_0T_\varnothing \xrightarrow {\sim} Q_i, \qquad
u=\sum_{r=0}^{m_i}f_i^rv_{m_i} \otimes u_r^{(i)} \longmapsto u_{m_i}^{(i)}.
\]
In particular, $\dim Q_i=w>0$ by~\eqref{balance}. We now determine the kernel in~\eqref{graded}. By Proposition~\ref{tubemodel} and~\eqref{sym}, a tuple $([s_I])_{|I|=p}$ with $s_I \in \Sing_{-2}T_I$ belongs to the kernel if and only if
\[
\sum_{|I|=p} s_I \equiv fy\pmod{M_{\ge p+1}} \qquad\text{for some }y \in \Sing_0M.
\]
\begin{itemize}[topsep=0pt, partopsep=0pt]
\setlength{\itemsep}{-1pt}
    \item For $p=1$, set $u=y_\varnothing \in U$. The term $f_{T_{\{i\}}}y_{\{i\}}$ in~\eqref{triangularF} vanishes in $Q_i$ by~\eqref{exactblock}. Hence
\[
[(fy)_{\{i\}}]=[f_i^{\ell_i}v_{m_i} \otimes u_{m_i}^{(i)}] \longmapsto u_{m_i}^{(i)}
\]
under~\eqref{QI}. Thus each component represents the same $u \in U$. Conversely, every $u \in U$ occurs by taking $y$ to be its lift of empty label in $M$. This proves~\eqref{graded} for $p=1$.
    \item For $p \ge 2$, all singleton components of $fy$ vanish, so $y_\varnothing=0$ by the preceding argument. If $y \ne 0$, choose $J$ of least cardinality with $y_J \ne 0$. By~\eqref{triangularF},
\[
(fy)_J=f_{T_J}y_J \ne 0,
\]
where the inequality follows from the injectivity of $f_{T_J}$. Since $fy \in M_{\ge p}$, we have $|J| \ge p$. Thus, for every $I$ with $|I|=p$, by~\eqref{exactblock},
\[
[s_I]=[(fy)_I]=[f_{T_I}y_I]=0.
\]
\end{itemize}

Taking the quotient by the diagonal gives~\eqref{introhead}. Since each $Q_I$ embeds in $\grH_{|I|}$, we have $B_I \cap G_{|I|+1}=\sum_{a \notin I} B_{I+a}$. Repeating this argument in the higher direct sums gives
\[
B_I \cap G_p=\sum_{J \supseteq I,\,|J|=p} B_J \qquad (p \ge |I| \ge 1).\qedhere
\]
\end{proof}

\smallskip
\begin{remark}
The choice of $b \in I$ in~\eqref{QI} amounts to taking $z_b=\infty$. Starting with $z_a=\infty$, this can be achieved by the M\"obius transformation $w=1/(z-z_b)$.

Write $c(x)=x(x+2)/2$ and let $C_J$ denote the Casimir on the factors indexed by $J \subseteq A$. For $s \in \Sing_{-2}M$,
\[
\left(c(m_i)+\sum_{j \ne i} \Omega_{ij}\right)s=\left(\tfrac12 h_i h+e_i f+f_i e\right)s=fe_i s.
\]
Since $fe_i s \in f\Sing_0M$, we have on $\HH$
\begin{equation}\label{rows}
\sum_{j \ne i} \Omega_{ij}=-c(m_i), \qquad
C_J=-\sum_{i \in J,\,j \notin J} \Omega_{ij}=C_{A \setminus J}.
\end{equation}
In particular, the pairs away from $b$ determine all the pair operators. Substituting the coordinates $w_i$ into~\eqref{KZ}, we obtain the additional scalar term
\[
-\sum_{i \ne a, b} \left(\sum_{j \ne i} \Omega_{ij}\right) \dl(z_i-z_b)=\sum_{i \ne a, b} c(m_i) \dl(z_i-z_b)\,\mathrm{Id}.
\]
\end{remark}
\subsubsection{Simplicity and spectra of the pair operators}\label{resmod}

\begin{defn}
A \emph{residue module} is a module over the algebra generated by the $\Omega_{ab}$, $a, b \in A$, $a \ne b$.
\end{defn}

In Proposition~\ref{tubemodel}, $M_{\supset I}$ is a tensor product of submodules, so each $\Omega_{ab}$ preserves $B_I$. In particular, the $Q_I$ are residue modules, independent of $\kappa$. For a tensor product $Z$ of highest weight $D$, write $Z[r]=Z\wt{D-2r}$ and $e_Z, f_Z, h_Z$ for the diagonal operators.
\begin{lem}\label{simple}
The residue modules $U$ and $Q_I$ for all nonempty admissible $I$ are simple.
\end{lem}

\begin{proof}
The case of $U$ follows from the double centralizer description. Indeed, take a finite PBW filtration piece of $U(\fg)^{\otimes |A|}$ mapping onto $\End T_\varnothing$ by Burnside. Taking diagonal invariants is exact on this piece. Consequently,
\[
\End_{\fg}(T_\varnothing)=\C\langle\Omega_{ab}:a<b\rangle
\]
by~\cite[Theorem~5.6 and (3.2c)]{Racah}, the one-factor Casimirs being scalar. The restriction to the trivial isotypic component is then $\End U$. This includes $Q_i$ by~\eqref{QI}.

Let $i, b$ be distinct elements of $I \in \cP$. We shall remove both factors, $b$ by division as in~\eqref{QI} and $i$ by the equation $e\xi=0$. Put
\[
\begin{aligned}
d &=t_I, \quad \lambda=-m_i-2, \quad Q_I \simeq \Sing_{m_b}(V_\lambda \otimes Y),\\
Y &=\bigotimes_{a \in I \setminus \{b, i\}}V_{-m_a-2} \otimes \bigotimes_{a \notin I} L_{m_a}.
\end{aligned}
\]
Denote the individual highest weights in $Y$ by $\lambda_a$ and its highest tensor by $v_Y$. Its weight is $L=\sum_{a \ne b, i} \lambda_a=2d+m_i+m_b+2$. Expand $\xi=\sum_{r=0}^d f_i^r v_\lambda \otimes y_r$ in the first factor. In view of~\eqref{ef},
\[
e\xi=0\ \Longleftrightarrow \ e_Yy_r=(r+1)(r-\lambda)y_{r+1} \qquad (0 \le r<d),
\]
as $y_d \in \C v_Y$. The numbers $r-\lambda=r+m_i+2$ are positive. Thus $y_0\in Y[d]$ is arbitrary. If $\pr_0\xi=y_0$ and $N_a=(\lambda_a-h_a)/2$, then $e_i\xi=-e_Y\xi$ gives
\begin{equation}\label{Ta}
\begin{aligned}
T_a y_0&:=\pr_0(\tfrac12\lambda\lambda_a-\Omega_{ia})\xi
=\lambda N_a y_0-\pr_0 f_a e_i\xi=(\lambda N_a+f_a e_Y)y_0,\\
\sum_{a\ne b,i}T_a&=\lambda d+f_Ye_Y.
\end{aligned}
\end{equation}
As $h_Y e_Y^r y_0=(\mu+2r)e_Y^r y_0$, $\mu=L-2d=m_i+m_b+2$, the identity $2f_Ye_Y=C_Y-c(h_Y)$ gives
\begin{equation}\label{strings}
2^p f_Y^pe_Y^p=\prod_{r=0}^{p-1}\bigl(C_Y-c(\mu+2r)\bigr) \qquad\text{on }Y[d].
\end{equation}
Let $\mathcal N$ be a nonzero residue submodule of $Y[d]$. Choose $r$ maximal with $e_Y^r \mathcal N \ne 0$ and take $u \in \mathcal N$ with $e_Y^r u \ne 0$. Using $T_a=\lambda N_a+f_a e_Y$ on all of $Y$, we have
\[
[e_Y^p, T_a]=p h_a e_Y^p+p(\lambda-p+1)e_a e_Y^{p-1}, \qquad p \ge 1.
\]
Taking $p=r+1$ and using $T_a u \in \mathcal N$, we obtain
\[
0=e_Y^{r+1}T_a u=(r+1)(\lambda-r)e_a e_Y^r u.
\]
Since $\lambda<0$ and each factor of $Y$ is simple,
\[
0 \ne e_Y^r u \in \bigcap_{a \ne b, i} \ker e_a=\C v_Y.
\]
Thus $r=d$. By~\eqref{Ta}, $C_Y=c(\mu)+2\sum_{a \ne b, i} T_a-2 \lambda d$ preserves $\mathcal N$. Taking $p=d$ in~\eqref{strings}, we get
\[
f_Y^dY[0]=f_Y^de_Y^d \mathcal N \subseteq \mathcal N.
\]
Suppose $f_Y^rY[d-r] \subseteq \mathcal N$ for some $1 \le r \le d$. For $y \in Y[d-r]$, using $L+\lambda=2d+m_b$, we get
\begin{equation}\label{move}
T_af_Y^ry-f_Y^rT_a y=r(m_b+r+1)f_Y^{r-1}f_a y \in \mathcal N.
\end{equation}
By PBW, $\sum_{a \ne b, i} f_aY[d-r]=Y[d-r+1]$. Thus $f_Y^{r-1}Y[d-r+1] \subseteq \mathcal N$, and descending induction gives $\mathcal N=Y[d]$.
\end{proof}

For a pair $j, h$, write $a=m_j+m_h$. In the notation of~\eqref{rows},
\[
A_{jh}=\Omega_{jh}-\frac{m_jm_h}{2}=\frac{C_{\{j, h\}}-c(a)}2, \qquad \epsilon_a(x)=\frac{c(x)-c(a)}2=\frac{(x+1)^2-(a+1)^2}{4}.
\]
Recall that $E_I(jh)=\Spec(A_{jh}|_{Q_I})$. We write $E_*(jh)=\Spec(A_{jh}|_U)$ for the common spectrum of the singleton quotients.

\begin{lem}\label{pairweights}
For $I \in \cP$, the exponents in $E_I(jh)$ are positive integers if $j, h \in I$ and nonpositive integers otherwise. The exponents in $E_*(jh)$ are nonpositive integers. For $m_j \le m_h$ and $M_0=m_j(m_h+1)$, we have
\begin{equation}\label{extreme}
E_*(jh) \subseteq [-M_0, 0], \qquad -M_0 \in E_I(jh) \quad (I \in \cP,\ h \in I,\ j \notin I).
\end{equation}
In particular, $U$ and the $Q_I$ for $I \in \cP$ are pairwise nonisomorphic as residue modules.
\end{lem}

\begin{proof}
For $I \in \cP$, the eigenvalues of $C_{\{j, h\}}$ on $Q_I$ have the form $c(x)$, where, up to interchanging $j$ and $h$,
\begin{equation}\label{tab:spectrum}
x=\begin{cases}
a+2+2r,& j, h \in I, \quad 0 \le r \le t_I,\\
a-2r,& j, h \notin I, \quad 0 \le r \le \min(m_j, m_h, t_I),\\
m_h-m_j+2r,& h \in I,\ j \notin I, \quad 0 \le r \le \min(m_j, t_I).
\end{cases}
\end{equation}
Let $d=t_I$. For $j, h \in I$, take $b=h$ and $i=j$ in the proof of Lemma~\ref{simple}. Then $\mu=a+2$ and $C_{\{j, h\}}=C_Y$ by~\eqref{rows}. As $e_Y^{d+1}Y[d]=0$,~\eqref{strings} gives
\[
\prod_{r=0}^d\bigl(C_{\{j, h\}}-c(a+2+2r)\bigr)=0.
\]
For $j, h \notin I$, the second line follows from the Clebsch--Gordan decomposition of $L_{m_j} \otimes L_{m_h}$ in degree at most $t_I$. For $U$, the same decomposition applies without the restriction $r \le t_I$.

Suppose $h \in I$ and $j \notin I$. Take $i=h$ and $b \in I \setminus \{h\}$ in~\eqref{Ta}. With $Y=L_{m_j} \otimes Z$, we get
\[
\begin{aligned}
A_{jh} &=-m_j(m_h+1)+(m_h+2)N_j-f_j(e_j+e_Z)\\
&=(N_j-m_j)(N_j+m_h+1)-f_je_Z.
\end{aligned}
\]
Since $f_je_Z$ raises the exponent of $f_j$, the matrix in the decomposition
\[
Y[d]=\bigoplus_{r=0}^{\min(m_j, d)} \C f_j^rv_{m_j} \otimes Z[d-r]
\]
is triangular with diagonal entries $\epsilon_a(m_h-m_j+2r)=(r-m_j)(r+m_h+1)$. The entry for $r=0$ is $-m_j(m_h+1)$. As in~\eqref{dimQ},
\[
\dim Z[d]=[x^d](1-x)^{2-|I|}\prod_{a \notin I \cup \{j\}}(1+x+\cdots+x^{m_a})>0,
\]
since for $|I|=2$ the degree of the product is $k+d-m_j \ge d$.

For the first two lines of~\eqref{tab:spectrum} we get $(r+1)(a+r+2)>0$ and $-r(a+1-r)\le0$, respectively, as required in~\eqref{extreme}. Finally, $I$ is the union of all pairs with positive exponents on $Q_I$, whereas $U$ has no such pair.
\end{proof}

\subsubsection{Adjacent extensions}\label{radstep}

\begin{lem}\label{nonsplit}
Let $\varnothing \ne I \subseteq A$ and $j \notin I$ with $J=I+j$ admissible. The inclusion $B_J \subseteq B_I$ induces a short exact sequence of residue modules and of $P_n$-modules
\begin{equation}\label{edge}
E_{I, J}=B_I\Big/\sum_{a \notin J} B_{I+a}, \qquad
0 \longrightarrow Q_J \longrightarrow E_{I, J} \longrightarrow Q_I \longrightarrow 0.
\end{equation}
This sequence is nonsplit as an extension of residue modules.
\end{lem}

\begin{proof}
In degree $|J|\ge2$, the kernel in~\eqref{graded} is zero. Consequently,
\[
B_J \cap \sum_{a \notin J} B_{I+a}=B_J \cap G_{|J|+1}=\sum_{a \notin J} B_{J+a},
\]
and~\eqref{introG} gives~\eqref{edge}.

We repeat the calculation of~\eqref{exactblock}, retaining the two labels $I$ and $J$. For $i \in I$, write $T_I=V_{-m_i-2} \otimes Y \otimes L_{m_j}$ and set
\[
Z=M_{\supset I}\Big/\sum_{a \notin J} M_{\supset I+a} \simeq V_{-m_i-2} \otimes Y \otimes V_{m_j}.
\]
By~\eqref{ef}, lifting each PBW monomial of $Z$ to the same monomial in $M_{\supset I}$ commutes with $e$. Thus~\eqref{divisibility} gives $E_{I, J} \simeq \Sing_{-2}Z/f\Sing_0Z$. Taking the remainder in $f_i$ as in~\eqref{QI}, we get
\begin{equation}\label{edge3}
0 \longrightarrow \Sing_{m_i}(Y \otimes V_{-m_j-2}) \longrightarrow \Sing_{m_i}(Y \otimes V_{m_j}) \longrightarrow \Sing_{m_i}(Y \otimes L_{m_j})\longrightarrow0.
\end{equation}

Suppose $S \simeq Q_I$ is the image of a section of residue modules. Write $\pi_s(\sum y_l \otimes f_j^lv_{m_j})=y_s$ and choose $r$ maximal with $\pi_r(S)\ne0$. Then
\begin{equation}\label{crosscoef}
0=\pi_{r+1}(\Omega_{bj}\xi)=e_b\pi_r(\xi) \qquad (b \ne i, j,\ \xi \in S).
\end{equation}
The common kernel of the $e_b$ on $Y$ is $\C v_Y$. Thus $\pi_r(S)=\C v_Y$, of weight $L=m_i+m_j+2+2t_J$ by~\eqref{reflect}. For $a=m_i+m_j$,~\eqref{rows} yields on $S$
\[
\pi_r A_{ij}=\tfrac12\pi_r(C_Y-c(a))=\epsilon_a(L)\pi_r.
\]
This puts $(t_J+1)(a+t_J+2)>0$ in $E_I(ij)$, contrary to Lemma~\ref{pairweights}.
\end{proof}

\subsection{The Leray filtration and iterated residues}\label{weight}

\subsubsection{The logarithmic complex}

Let $j\colon X_z \hookrightarrow \bar X$ be the inclusion and $\tau_{\le l}$ the good truncation in the analytic topology. We index the Leray filtration of $j$ on $T$ and its dual on $H$ by
\begin{align}
W_{k+l}T &=\im\left(\mathbb H^k(\bar X, \tau_{\le l}Rj_*\LL) \longrightarrow H^k(X_z, \LL)\right)_{\alt}, \label{leray}\\
W_{-d}H &=(W_{d-1}T)^\perp.\label{dualW}
\end{align}
In particular, $W_{k-1}T=0$.

\begin{remark}
For $1/\kappa \in \R \setminus \Q$ in Theorem~\ref{mainA}, the local system $\LL$ is unitary. This also holds in Theorem~\ref{mainE} if $1/\kappa$ and all the free weights are real. On the $\LL$-summand of the complexified real system, the Leray term in bidegree $(k-l, l)$ has weight $(k-l)+2l=k+l$ by~\cite{Tim}. Thus the shift in~\eqref{leray} gives the classical weight filtration.
\end{remark}

Retain the frame of~\eqref{Period}. We use the following form of the residue filtration~\cite{Tim}.
\begin{align*}
K^q &=\Omega^q_{\bar X}(\log \Delta),&
\nabla &=\dd+\frac{\dl\Psi_{k, n}}{\kappa} \wedge,\\
P_lK^q &=\bigcap_{|I|=l+1} \ker(\Res_I|_{K^q}),&
\nabla P_lK^q & \subseteq P_lK^{q+1}.
\end{align*}
For example, where $\Delta_0$ has equation $x_1 \cdots x_s=0$, one has
\[
P_lK^q=\sum_{\substack{1 \le i_1<\cdots<i_a \le s\\0 \le a \le l}}
\Omega_{\bar X}^{q-a}(\log\Delta_*) \wedge
\frac{\dd x_{i_1}}{x_{i_1}} \wedge \cdots \wedge \frac{\dd x_{i_a}}{x_{i_a}}.
\]

\begin{lem}\label{trunc}
Assume~\eqref{G}. The inclusion $P_lK^\bullet \subset K^\bullet$ realizes $\tau_{\le l}Rj_*\LL \to Rj_*\LL$.
\end{lem}

\begin{proof}
On $\bar X\setminus\Delta_*$ a local flat frame reduces the assertion to~\cite{Tim} for constant coefficients. At any $y\in\Delta_*$ we claim
\[
H^*((P_lK^\bullet)_y)=H^*(K^\bullet_y)=H^*((Rj_*\LL)_y)=0.
\]

Choose one branch $x=0$ of $\Delta_*$ through the point. Its residue $\beta$ is nonintegral. The normal circle thus contributes an acyclic tensor factor
\[
\C \xrightarrow {\ e^{-2\pi\ii\beta}-1\ } \C
\]
to the local torus complex, regardless of the other branches. After removing the regular part of the connection by a change of frame, put $E=x\partial_x$. On each logarithmic coordinate wedge $\alpha$, we have
\[
(\nabla\iota_E+\iota_E \nabla)(x^\nu\alpha)=(\nu+\beta)x^\nu\alpha.
\]
Hence $h_\nu=(\nu+\beta)^{-1}\iota_E$ contracts both complexes in degree $\nu$. The multipliers are bounded and $\iota_E$ only removes $\dl x$.
\end{proof}

\subsubsection{The annihilator of the tube space}\label{weightsproof}

\begin{lem}\label{strict}
For $p \ge 1$, we have
\[
G_p^\perp=W_{k+p-1}T, \qquad G_p=W_{-k-p}H, \qquad (\grH_p)^\vee \simeq \Gr^W_{k+p}T.
\]
\end{lem}

\begin{proof}
If $|I|=p$, then $\Res_I$ kills $P_{p-1}K^\bullet$. Thus~\eqref{tube} gives, by Lemma~\ref{trunc} and~\eqref{leray},
\begin{equation}\label{easy}
W_{k+p-1}T \subseteq G_p^\perp.
\end{equation}

For the converse, take $\eta \in (H/G_p)^\vee$. By~\eqref{Period}, an extension $\lambda \in (M\wt{-2})^\vee$ of the induced functional on $\Sing_{-2}M$ represents $\eta$ by the logarithmic form $\beta=\lambda(\omega \otimes v_{m_\infty})$. We require
\begin{equation}\label{twokernels}
\lambda(fM\wt0)=0, \qquad \lambda(M_{\ge p}\wt{-2})=0.
\end{equation}
Indeed, $-\sum_{i=1}^n f_i \equiv f_\infty\bmod f$ and~\eqref{formshape} gives
\[
\Res_I\beta \in \lambda\bigl(g_IM \cap M\wt{-2}\bigr)\,\Omega^{k-p}_{D_I^\circ}=0 \qquad (|I|=p).
\]
Each residue vanishes on a dense open stratum, hence on the entire intersection. Thus $\beta \in \Gamma(\bar X, P_{p-1}K^k)$.

To obtain~\eqref{twokernels}, dualize the map induced by~\eqref{sym} and Proposition~\ref{tubemodel},
\begin{equation}\label{strictformula}
H/G_p \longrightarrow M\wt{-2}\Big/\bigl(fM\wt0+M_{\ge p}\wt{-2}\bigr).
\end{equation}
To see that this map is injective, write a representative in its kernel as $s=fu+y \in \Sing_{-2}M$, with $u \in M\wt0$ and $y \in M_{\ge p}\wt{-2}$. Absorbing $fu_I$ for $|I| \ge p$ into $y$, we have
\[
u=\sum_{|I|<p} u_I, \qquad feu=efu=-ey \in M_{\ge p}.
\]
On $(M/M_{\ge p})\wt2$, the diagonal blocks of $f$ in~\eqref{triangularF} are injective, also for $I=\varnothing$ since $T_\varnothing$ is finite-dimensional. Thus $eu \in M_{\ge p}$. But $e$ preserves exact labels, so $eu=0$, and then $ey=0$. This gives
\[
s \in f\Sing_0M+(\Sing_{-2}M \cap M_{\ge p}),
\]
proving injectivity. Lemma~\ref{trunc} puts $[\beta]=\eta$ in $W_{k+p-1}T$, proving equality in~\eqref{easy}. Apply~\eqref{dualW} for the other two assertions.
\end{proof}

\subsubsection{Semisimplicity for rational parameters}

\begin{lem}\label{finiteweight}
If $1/\kappa \in \Q$, the $P_n$-modules $\grH_p$ are semisimple.
\end{lem}

\begin{proof}
In the Leray spectral sequence of $j$, Lemma~\ref{strict} identifies $(\grH_p)^\vee$ with the alternating part of $E_\infty^{k-p, p}$. We show that $E_2^{k-p, p}$ is already semisimple.

Let $D$ run over the $p$-fold intersections in $\Delta_0$, including $D=\bar X$ for $p=0$. Set $Z_D=D \setminus \Delta_*$, $\LL_D=\overline{\LL}|_{Z_D}$ and $a=k-p$. Then
\[
E_2^{a, p}=H^a(\bar X, R^pj_*\LL) \simeq \bigoplus_D H_c^a(Z_D, \LL_D) \xrightarrow {\sim}\bigoplus_D H^a(Z_D, \LL_D).
\]
For the first isomorphism, tensor~\cite[(3.1.8.2)]{Del} with $\overline{\LL}$ off $\Delta_*$ and extend by zero. Indeed, at $\Delta_*$ the normal circle of Lemma~\ref{trunc} kills the stalk cohomology on $\bar X$ and also on each $D$ through the point. The latter vanishing gives the second isomorphism.

For $1/\kappa \in \Q$, take a finite cyclic \'etale cover $Y \to Z_D$ trivializing $\LL_D$ in the family. Over a dense Zariski open $B^\circ \subseteq B$, choose a smooth projective relative compactification $\bar Y$. For the character $\chi$ corresponding to $\LL_D$, the map
\[
H_c^a(Y, \C)_\chi \longrightarrow H^a(\bar Y, \C) \longrightarrow H^a(Y, \C)_\chi
\]
is the isomorphism on the $D$-summand, with projection to $\chi$ understood on the right. Thus each summand is a subquotient of a semisimple $\pi_1(B^\circ)$-module by~\cite[Theorem~(4.2.6)]{Del}. Since $\pi_1(B^\circ) \twoheadrightarrow P_n$, the assertion follows.
\end{proof}

\subsection{The radical filtration}\label{radical}\label{radaction}

Let $\rho\colon P_n \to \GL(H)$ be the topological monodromy representation and set
\[
\GG=\overline{\rho(P_n)}^{\,\mathrm{Zar}}, \qquad R=R_u(\GG), \qquad \uu=\Lie R.
\]
By Zariski density, the $P_n$-submodules of any subquotient of $H$ are precisely its $\GG$-submodules.

\begin{lem}\label{radlemma}
For every subquotient $Y$ of $H$ and every $d \ge 1$,
\begin{equation}\label{radicaleq}
\rad Y=\uu Y, \qquad \rad^dH=\Span_\C\{X_d \cdots X_1v:X_1, \ldots, X_d \in \uu,\ v \in H\}.
\end{equation}
\end{lem}

\begin{proof}
By~\cite[Lemma~19.16 and Corollary~22.43]{Milne}, a finite-dimensional $\GG$-module is semisimple if and only if $R$ acts trivially on it. As $R=\exp(\uu)$, the largest semisimple quotient of $Y$ is $Y/\uu Y$. Iteration gives~\eqref{radicaleq}.
\end{proof}

We now consider the action of $\uu$ on the $P_n$-modules $E_{I, J}$ introduced in Section~\ref{radstep}. In this subsection and in Section~\ref{lower}, we assume that each $\grH_s=G_s/G_{s+1}$ is semisimple as a $P_n$-module. This follows from Lemma~\ref{finiteweight} for rational $1/\kappa$ and will follow from Proposition~\ref{mono} when $1/\kappa \notin \Q$.

By Lemma~\ref{radlemma}, $\uu G_s=\rad G_s \subseteq G_{s+1}$. Each $\xi \in \uu$ induces a map $\xi_s\colon \grH_s \to \grH_{s+1}$ given by $\xi_s[v]=[\xi v]$. Define
\begin{equation}\label{Wlie}
\WW=\im\left(\uu \xrightarrow {\ \xi \mapsto (\xi_s)_s\ }\bigoplus_{s \ge 0} \Hom(\grH_s, \grH_{s+1})\right).
\end{equation}
Since $R$ is normal in $\GG$, the space $\WW$ is stable under conjugation by the graded monodromy.

We identify $Q_{\{i\}}$ with $U_i \subseteq \grH_1$ as in~\eqref{introhead}. For each admissible $I$ with $|I|=s \ge 1$, Proposition~\ref{pieces} gives
\[
\uu B_I \subseteq B_I \cap G_{s+1}=\sum_{j \notin I} B_{I+j}.
\]
Passing to the graded pieces, we obtain
\begin{equation}\label{allowed}
\WW U_i \subseteq \bigoplus_{\substack{P \in \cP,\ |P|=2\\ i \in P}}Q_P, \qquad
\WW Q_I \subseteq \bigoplus_{\substack{j \notin I\\ I+j \in \cP}}Q_{I+j} \quad (I \in \cP).
\end{equation}
For $J=I+j$ as in~\eqref{edge} and $X \in \WW$, write
\[
X_{J, I}=\pr_J \circ X|_{Q_I}, \qquad \WW_{J, I}=\{X_{J, I}:X \in \WW\}.
\]

\begin{lem}\label{radcriterion}
Suppose that $U$ and the $Q_I$ for $I \in \cP$ are simple $P_n$-modules and that every extension~\eqref{edge} is nonsplit as an extension of $P_n$-modules. Then
\begin{equation}\label{ends}
\bigcap_{X \in \WW_{J, I}} \ker X=0, \qquad \WW_{J, I}Q_I=Q_J \qquad (J=I+j).
\end{equation}
If, in addition, $\grH_s$ is multiplicity-free for each $s \ge 2$, then $\rad G_s=G_{s+1}$ for all $s \ge 1$.
\end{lem}

\begin{proof}
Fix $J=I+j$ as in~\eqref{edge} and let $s=|I|$. Since $Q_I$ is simple and~\eqref{edge} is nonsplit, we have
\[
0 \ne \rad E_{I, J} \subseteq Q_J.
\]
The simplicity of $Q_J$ gives $\rad E_{I, J}=Q_J$. For $\xi \in \uu$ with image $X \in \WW$ and $v \in B_I$, the class of $\xi v$ in $E_{I, J}$ is $\pr_J\xi_s[v]=X_{J, I}[v]$. By Lemma~\ref{radlemma},
\[
\WW_{J, I}Q_I=\uu E_{I, J}=\rad E_{I, J}=Q_J.
\]
As $\WW_{J, I}$ is a $P_n$-submodule of $\Hom(Q_I, Q_J)$, its common kernel is a proper submodule of $Q_I$, hence zero.

Now assume that $\grH_s$ is multiplicity-free for $s \ge 2$. By~\eqref{ends}, the submodule $\WW\grH_s$ projects onto every simple summand of $\grH_{s+1}$ for $s \ge 1$. Multiplicity one gives $\WW\grH_s=\grH_{s+1}$, or equivalently,
\[
G_{s+1}=\uu G_s+G_{s+2}.
\]
Descending induction on $s$ gives $G_{s+1}=\uu G_s=\rad G_s$.
\end{proof}

\subsection{The lower central series}\label{lower}

Let $\gamma_1\uu=\uu$ and $\gamma_{d+1}\uu=[\uu, \gamma_d\uu]$. By~\cite[Theorem~14.37]{Milne}, the exponential correspondence identifies the lower central series of $\uu$ and $R$, i.e.,
\[
\gamma_dR=\exp(\gamma_d\uu).
\]
Each $\xi \in \uu$ is nilpotent on $H$ since $\xi G_s \subseteq G_{s+1}$. Thus $(\exp\xi-1)H=\xi H$. Expanding the iterated brackets in $\gamma_d\uu$ and applying~\eqref{radicaleq}, we obtain
\begin{equation}\label{lowerincl}
(\gamma_dR-1)H=(\gamma_d\uu)H \subseteq \rad^dH.
\end{equation}

If $\xi_i \in \uu$ has image $X_i \in \WW$, then, for $v \in G_s$,
\[
\xi_d \cdots\xi_1 v \in G_{s+d}, \qquad
[\xi_d \cdots\xi_1v]=X_d \cdots X_1[v] \in \grH_{s+d}.
\]
In particular, $\rad^dG_s \subseteq G_{s+d}$, so that $\rad^dH \subseteq G_{d+1}=W_{-k-d-1}H$ by Lemma~\ref{strict}. Taking iterated brackets gives $P_n$-submodules
\[
\cC_d=\im\left(\gamma_d\uu \longrightarrow \bigoplus_s \Hom(\grH_s, \grH_{s+d})\right), \qquad
\cC_1=\WW, \quad \cC_{d+1}=[\WW, \cC_d].
\]
\begin{lem}\label{lift}
Let $G_b=H$. If $\cC_d\grH_b=\grH_{b+d}$ for $d=1, 2, \ldots$, then $G_{b+d}=\rad^dH=(\gamma_dR-1)H$ for all such $d$.
\end{lem}

\begin{proof}
The hypothesis and~\eqref{lowerincl} give
\begin{align*}
G_{b+d} &=(\gamma_d\uu)H+G_{b+d+1}=\sum_{r \ge d} (\gamma_r\uu)H\\
&=(\gamma_dR-1)H \subseteq \rad^dH \subseteq G_{b+d}.
\end{align*}
The sum is finite, with each term contained in the first.
\end{proof}

If $XU_i=0$, then $[X, Y]v=XYv$ for $v \in U_i$. The spectral condition below allows us to impose $XU_i=0$ while keeping $XYv\ne0$. For rational $1/\kappa$, it follows from~\eqref{Bcond}.

\begin{prop}\label{keep}
Assume all the hypotheses of Lemma~\ref{radcriterion}, including multiplicity one for $s\ge2$. Put
\[
\mathcal A_i=\bigoplus_{\substack{P \in \cP,\ |P|=2\\ i \in P}} \Hom(U_i, Q_P).
\]
Suppose that for each $T_0 \in \cP$ with $|T_0| \ge 3$ and each $i \in T_0$, there exist $j \in T_0 \setminus \{i\}$, a graded monodromy operator $g$ and an eigenvalue $\lambda$ of $g$ on $Q_{T_0 \setminus \{j\}}$ such that
\begin{equation}\label{spectraltest}
\Spec\left(\lambda^{-1}g|_{Q_{T_0}}\right) \cap \Spec\left(\Ad g|_{\mathcal A_i}\right)=\varnothing.
\end{equation}
Then
\begin{equation}\label{fixed}
Q_{T_0} \subseteq \cC_{p-1}U_i \qquad (T_0 \in \cP,\ |T_0|=p \ge 2,\ i \in T_0).
\end{equation}
In particular, $(\gamma_dR-1)H=G_{d+1}$ for all $d \ge 1$.
\end{prop}

\begin{proof}
We prove~\eqref{fixed} by induction on $p$. Since $\cC_{p-1}U_i$ is a $P_n$-submodule of the multiplicity-free module $\grH_p$, it suffices to show that
\[
\pr_{T_0}\cC_{p-1}U_i \ne 0.
\]
For $p=2$, this follows from~\eqref{ends}.

Let $p \ge 3$. Choose $j, g, \lambda$ as in~\eqref{spectraltest} and write $S_0=T_0 \setminus \{j\}$. Take $0 \ne v \in Q_{S_0}$ with $gv=\lambda v$. By induction, $Q_{S_0} \subseteq \cC_{p-2}U_i$, so we may write
\[
v=\sum_\nu Y_\nu v_\nu, \qquad Y_\nu \in \cC_{p-2}, \quad v_\nu \in U_i.
\]

By~\eqref{ends}, choose $X' \in \WW$ with $X'_{T_0, S_0}v \ne 0$. Let $h$ be the minimal polynomial of $\Ad g$ on $\mathcal A_i$ and define
\[
X=h(\Ad g)X' \in \WW.
\]
By~\eqref{allowed}, $X'|_{U_i} \in \mathcal A_i$, whereas~\eqref{spectraltest} implies that $h(\lambda^{-1}g|_{Q_{T_0}})$ is invertible. Using $gv=\lambda v$, we obtain
\begin{equation}\label{selector}
X|_{U_i}=h(\Ad g)(X'|_{U_i})=0, \qquad
X_{T_0, S_0}v=h(\lambda^{-1}g|_{Q_{T_0}})X'_{T_0, S_0}v \ne 0.
\end{equation}
Consequently,
\begin{equation}\label{bracket}
\pr_{T_0}\sum_\nu[X, Y_\nu]v_\nu=\pr_{T_0}\sum_\nu XY_\nu v_\nu=X_{T_0, S_0}v \ne 0.
\end{equation}
Since $[X, Y_\nu] \in \cC_{p-1}$, this proves~\eqref{fixed}.

Summing over all $T_0 \in \cP$ of cardinality $p$ gives $\cC_{p-1}\grH_1=\grH_p$ for $p \ge 2$. The last assertion follows from Lemma~\ref{lift} with $b=1$.
\end{proof}

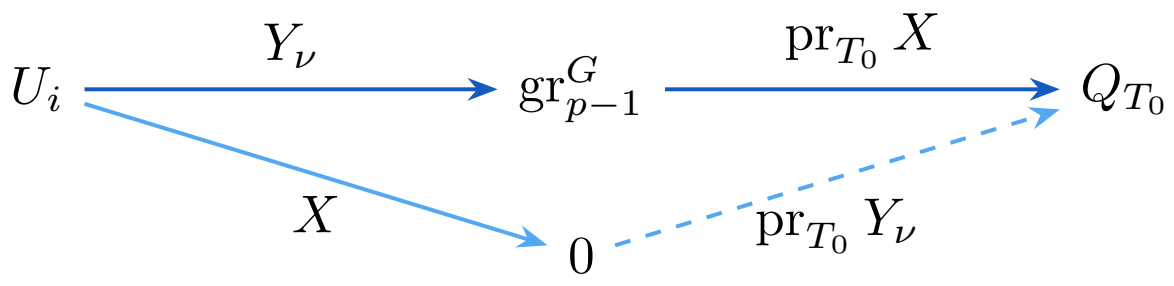
\begin{figure}[H]
\kzfigure
\begin{tikzpicture}[font=\small,text=black]
\node (u) at (0,0) {$U_i$};
\node (s) at (3.6,0) {$\grH_{p-1}$};
\node (t) at (7.2,0) {$Q_{T_0}$};
\node (zero) at (3.6,-1.1) {$0$};
\draw[arr] (u)--node[above] {$Y_\nu$} (s);
\draw[arr] (s)--node[above] {$\pr_{T_0}X$} (t);
\draw[arr,draw=KZLightBlue] (u)--node[below] {$X$} (zero);
\draw[arr,draw=KZLightBlue,dashed] (zero)--node[below] {$\pr_{T_0}Y_\nu$} (t);
\end{tikzpicture}
\caption{The two compositions in~\eqref{bracket}. The lower path vanishes by~\eqref{selector}.}
\label{fig:bracket}
\end{figure}
\subsection{Proofs of Theorems A and B}\label{proofs}

Under~\eqref{balance} and~\eqref{G}, Proposition~\ref{pieces} and Lemma~\ref{strict} give
\[
H=G_1, \qquad G_p=W_{-k-p}H \qquad (p \ge 1).
\]
This proves part~(1) of Theorem~\ref{mainB}. For $1/\kappa \notin \Q$, condition~\eqref{G} is automatic.

\subsubsection{Monodromy and residue operators}\label{irrational}

Fix all coordinates except $z_i$. On this line, the connection in~\eqref{KZ} has residue $-\mathcal R_{ij}/\kappa$ at $z_j$, where
\[
\mathcal R_{ij}=\Omega_{ij} \quad (j \ne i, \infty), \qquad
\mathcal R_{i\infty}=-\sum_{j \ne i, \infty} \Omega_{ij}=\Omega_{i\infty}+c(m_i)
\]
by~\eqref{rows}. Write $\mathcal R_{ij}=A_{ij}+a_{ij}$ with $a_{ij}$ scalar. On $Q_I$, the residue and a positive $ij$-meridian $g$ have respective eigenvalues~\cite[II, Corollary~1.17.2]{DelRS}
\[
\beta_e=-\frac{a_{ij}+e}{\kappa}, \qquad
\exp(-2\pi\ii\beta_e)=\eta_{ij}q^e, \qquad \eta_{ij}=\exp(2\pi\ii a_{ij}/\kappa), \quad e \in E_I(ij).
\]
The scalar cancels on passing to $\Hom$, giving
\begin{equation}\label{meridian}
\Spec\left(\Ad g\big|_{\Hom(Q_S, Q_{T_0})}\right)=\{q^{e'-e}:e' \in E_{T_0}(ij),\ e \in E_S(ij)\}.
\end{equation}

To realize the trivial bundle as Deligne's extension~\cite[II, Proposition~5.4]{DelRS}, choose representatives modulo $\Z$ at each puncture containing all $\beta_e$. By Lemma~\ref{pairweights}, $e, e' \in E(ij)$ are integers, so
\[
\beta_e-\beta_{e'}=\frac{e'-e}{\kappa} \in \Z \quad \Longleftrightarrow \quad
\begin{cases}
e'=e,& 1/\kappa \notin \Q,\\
e' \equiv e\pmod N,& 1/\kappa=u/N.
\end{cases}
\]
In the rational case, this choice is possible exactly under~\eqref{D}.

\begin{lem}\label{line}
Assume $1/\kappa \notin \Q$. On $H$ the residue submodules and the $P_n$-submodules coincide. More generally, let $Y$ be obtained from $H$ by taking constant subquotients, direct sums, duals or tensor products. For $S \subseteq Y$ we have
\[
P_n S=S\ \Longleftrightarrow \ \Omega_{ij}^Y S \subseteq S \quad (1 \le i<j \le n).
\]
\end{lem}

\begin{proof}
Only the implication to the right needs proof, by~\eqref{KZ} and~\eqref{rows}. On the $z_i$-line through the base point, put $r=\dim S$ and take the Deligne extension $\mathcal S$ of the local subsystem with fiber $S$. We may use a set of representatives containing $\kappa^{-1}\Q$, since
\[
\Spec(\mathcal R_{ij}^Y) \subseteq \Q, \qquad
\kappa^{-1}\Q \cap \Z=\{0\}.
\]
The first inclusion follows from Lemma~\ref{pairweights}, as the operations on $Y$ introduce only sums and negatives of eigenvalues. By exactness, $\mathcal S$ is a subbundle of $Y \otimes \OO_{\PP^1}$, and
\begin{equation}\label{degflat}
\deg \mathcal S=-\sum_{j \ne i} \Res_{z_j}\nabla_{\det \mathcal S}=\frac{1}{\kappa}\sum_{j \ne i} \Tr(\mathcal R_{ij}^Y|_{\mathcal S_{z_j}})=0.
\end{equation}
Indeed, the sum of traces is rational and the degree is integral. Hence the Pl\"ucker map of $\mathcal S$ has degree zero, i.e., $\mathcal S_x=S$ throughout $\PP^1$. At $x=z_j$ this gives the assertion for $\Omega_{ij}^Y$.
\end{proof}

For $1/\kappa=u/N$, the degree in~\eqref{degflat} need no longer vanish. We use~\eqref{D} to extend homomorphisms instead.

\begin{lem}\label{flatHom}
For $Y, Z \in \{U, Q_I, E_{I, J}\}$, assume~\eqref{D} in case $1/\kappa \in \Q$. Then
\[
\Hom_{P_n}(Y, Z)=\bigcap_{i<j} \ker\bigl(P \mapsto \Omega_{ij}^ZP-P\Omega_{ij}^Y\bigr).
\]
\end{lem}

\begin{proof}
On a $z_i$-line,~\eqref{introhead} and~\eqref{edge} allow the same choice of representatives for $Y$ and $Z$. By functoriality a horizontal map extends across the punctures and belongs to
\[
H^0(\PP^1, \OO_{\PP^1}) \otimes \Hom(Y, Z)=\Hom(Y, Z).
\]
Thus the horizontal translate of $P \in \Hom_{P_n}(Y, Z)$ is independent of each $z_i$, and
\begin{equation}\label{mapeqn}
0=\kappa\,\dd P=\sum_{1 \le i<j \le n} (\Omega_{ij}^ZP-P\Omega_{ij}^Y) \dl(z_i-z_j).
\end{equation}
The residues give the finite pairs and~\eqref{rows} gives the others. Conversely, every map in the intersection is horizontal by~\eqref{KZ}.
\end{proof}

\subsubsection{Simplicity and nonsplit extensions}\label{simplicity}

\begin{prop}\label{mono}
Assume~\eqref{balance}. If $1/\kappa$ is rational, assume also~\eqref{G} and~\eqref{D}. The $P_n$-modules $U$ and $Q_I$, $I \in \cP$, are simple and pairwise nonisomorphic. Every extension~\eqref{edge} is nonsplit as an extension of $P_n$-modules, and $\rad G_s=G_{s+1}$ for $s \ge 1$.
\end{prop}

\begin{proof}
Let $Y$ denote $U$ or a $Q_I$, $I \in \cP$. If $1/\kappa \notin \Q$, Lemma~\ref{line} reduces simplicity to Lemma~\ref{simple}. If $1/\kappa \in \Q$, a submodule has the form $PY$ for an equivariant idempotent $P$ by Lemma~\ref{finiteweight}. In this case
\[
P^2=P, \qquad P \in \End_{P_n}Y=\bigcap_{i<j} \ker[\Omega_{ij}^Y,-]=\C\,1_Y
\]
by Lemmas~\ref{flatHom} and~\ref{simple}. Hence $PY=0$ or $Y$.

Lemma~\ref{flatHom} also carries an isomorphism or a section of~\eqref{edge} to one of residue modules. Lemmas~\ref{pairweights} and~\ref{nonsplit} exclude both for distinct labels. We now have multiplicity one in~\eqref{introhead} for $s\ge2$, so Lemma~\ref{radcriterion} applies.
\end{proof}

This proves part~(2) of Theorem~\ref{mainB}. In particular, $\rad^dH=G_{d+1}$ in both cases.

\subsubsection{Spectral separation and commutator images}\label{brackets}

\begin{proof}[Conclusion of the proofs of Theorems~\ref{mainA} and~\ref{mainB}]
Fix $i \in K \in \cP$, $|K|\ge3$, and write $K=S+j$ with $i, h \in S$, $h \ne i$, $m_j \le m_h$. Put $M_0=m_j(m_h+1)$. For the $jh$-meridian,~\eqref{extreme} gives $\lambda=\eta_{jh}q^{-M_0} \in \Spec(g|_{Q_S})$. By~\eqref{meridian}, the two spectra in~\eqref{spectraltest} are $q^{\Sigma_1}$ and $q^{\Sigma_2}$, where $q^\Sigma=\{q^e:e \in \Sigma\}$ and
\[
\begin{aligned}
\Sigma_1 &=E_K(jh)+M_0 \subseteq (M_0, \infty),\\
\Sigma_2 &=\bigcup_{\substack{b \ne i\\t_{ib} \ge 0}}\bigl(E_{ib}(jh)-E_i(jh)\bigr)
\subseteq (-\infty, 0]-[-M_0, 0]=(-\infty, M_0].
\end{aligned}
\]
Here we used $jh \subseteq K$, $jh \ne ib$ and Lemma~\ref{pairweights}. Thus $\Sigma_1 \cap \Sigma_2=\varnothing$. If $q$ has finite order $N$, choose $j, h$ by~\eqref{Bcond} so that the intersection stays empty modulo $N$. This verifies~\eqref{spectraltest} in both cases, and Propositions~\ref{mono} and~\ref{keep} give, for $d\ge1$,
\[
(\gamma_dR-1)H=G_{d+1}=\rad^dH=W_{-k-d-1}H,
\]
the last equality by Lemma~\ref{strict}.

Suppose $N \ge k^2$. The orders in~\eqref{G} have absolute value at most $k(k-1)<N$. For any pair $j, h$, put
\[
a=m_j+m_h, \qquad d=\frac{a+1}{2}, \qquad J_{jh}=[-d^2, (k-d)^2].
\]
Since $0<d<k$ by~\eqref{balance},
\begin{equation}\label{expinterval}
|J_{jh}|=d^2+(k-d)^2=k^2-2d(k-d)<N.
\end{equation}
Every exponent $\epsilon_a(x)=(x+1)^2/4-d^2$ is at least $-d^2$. Positive exponents come from the first line of~\eqref{tab:spectrum}, with $r \le t_I \le k-a-2$, so
\[
\epsilon_a(a+2+2r)=(r+1)(a+r+2) \le k(k-a-1)=(k-d)^2-d^2.
\]
Hence $E(jh) \subseteq J_{jh}$. For $K, i, j, h$ as above, $4M_0 \le (m_j+m_h+1)^2=4d^2$, giving
\[
\Sigma_2 \subseteq [-d^2, M_0], \qquad \Sigma_1 \subseteq (M_0, (k-d)^2].
\]
Reduction modulo $N$ is injective on $J_{jh} \cap \Z$ by~\eqref{expinterval}, proving both~\eqref{D} and~\eqref{Bcond}.
\end{proof}

\medskip

\section{Submodules and the proofs of Theorems C and D}\label{proofC}

Assume the hypotheses of Theorem~\ref{mainC}. Given a submodule $N_2\subseteq G_2$ and a subspace $L\subseteq D$, consider the sequence
\[
0\longrightarrow G_2/N_2\longrightarrow H/N_2\longrightarrow U\otimes D\longrightarrow0.
\]
A splitting over $U\otimes L$ has image $N/N_2$, where $N\cap G_2=N_2$ and $(N+G_2)/G_2=U\otimes L$. Such a $P_n$-equivariant splitting is unique if it exists, since~\eqref{introhead} and Proposition~\ref{mono} give
\[
\Hom_{P_n}(U\otimes L,G_2/N_2)=0.
\]
We use the algebra $\cA=\Span_\C\rho(P_n)$ as follows.
\begin{itemize}[topsep=3pt, partopsep=3pt]
\setlength{\itemsep}{-1pt}
\item The nonsplit extensions~\eqref{edge} determine the adjacent blocks of $\cA$. We multiply them along chains in $\cP$.
\item For $N_2=\sum_{I\in\cF}B_I$ with $\cF$ upper, the blocks into $Q_{ij}$ for $ij\notin\cF$ impose $x_i=x_j$ on $L$. Intertwining the adjacent blocks gives~\eqref{hom1} and~\eqref{hom2}.
\item For $\ell_b$ minimal, the components of $\mathcal G-b$ index the indecomposable summands of $H$.
\end{itemize}

\subsection{The monodromy algebra}\label{corners}

The quotient $H_*=H/G_2=U \otimes D$ has multiplicity space $D$. For $n>1$, no element of $\cA$ acts on $H_*$ as a projection onto a single copy of $U$. A single projection $p_*\in \cA$ with kernel $G_2$ suffices, since every submodule $N$ then satisfies
\[
N=p_*N \oplus (N \cap G_2).
\]
To construct $p_*$, use Proposition~\ref{mono}. The annihilators of $U$ and the $Q_I$, $I \in \cP$, are distinct maximal two-sided ideals in $\cA$. By Burnside's theorem and the Chinese remainder theorem,
\begin{equation}\label{diagonal}
\cA \longrightarrow \End U \times \prod_{I \in \cP} \End Q_I
\end{equation}
is onto. Take a preimage $a$ of a tuple of distinct scalars $\lambda_*,\lambda_I$. One can read off the minimal polynomial of $a$ from~\eqref{introhead}. Indeed,
\[
(a-\lambda_*)H \subseteq G_2, \qquad
\Bigl(\prod_{|I|=s} (a-\lambda_I)\Bigr)G_s \subseteq G_{s+1} \qquad (s\ge2),
\]
so its roots are simple. For $\sigma \in \{*\} \cup \cP$ let $p_\sigma \in \C[a]$ be the projection onto $\ker(a-\lambda_\sigma)$. Each eigenvalue occurs in a single graded piece. Hence $\ker p_*=G_2$, and the quotient maps give
\begin{equation}\label{split}
H=p_*H \oplus \bigoplus_{I \in \cP} p_IH \simeq (U \otimes D) \oplus \bigoplus_{I \in \cP} Q_I.
\end{equation}

The kernel of~\eqref{diagonal} sends $G_s$ into $G_{s+1}$ for every $s \ge 1$ by~\eqref{introhead}. Since this kernel is nilpotent and the quotient is semisimple, it equals $\cJ=\Jac\cA$.

Each $p_\sigma$ preserves every $B_I$. By~\eqref{graded}, the image of $B_I$ in $\grH_{|I|}$ is $Q_I$ for $I \in \cP$ and $U \otimes \C v_i$ for $I=\{i\}$. In either case the kernel is $\sum_{j \notin I} B_{I+j}$. Descending induction on $|I|$ gives
\begin{align}
B_i &=(U \otimes \C v_i) \oplus \bigoplus_{K \in \cP,\,i \in K} Q_K, \label{BiCoord}\\
B_I &=\bigoplus_{K \in \cP,\,I \subseteq K} Q_K \qquad (I \in \cP).\label{BIcoord}
\end{align}

For $K \in \cP$ set
\[
\delta_{ij}([x])=x_i-x_j, \qquad \Delta_K=\Span\{\delta_{ij}:i, j \in K\} \subseteq D^\vee.
\]
Under the identification $D^\vee=\{(d_a) \in \C^A:\sum_a d_a=0\}$, $\Delta_K$ consists of the functionals supported on $K$. For any fixed $j \in K$, the $\delta_{ij}$ with $i \in K \setminus \{j\}$ form a basis of $\Delta_K$.

\begin{prop}\label{algebra}
In~\eqref{split} the blocks of $\cA$ vary independently. The diagonal blocks are $\End U \otimes 1_D$ and $\End Q_I$, $I \in \cP$, and the remaining blocks are
\begin{align}
p_K\cA p_I &=
\begin{cases}
\Hom(Q_I, Q_K),& I \subsetneq K,\\
0,& I\not \subseteq K,
\end{cases}
&& (I, K \in \cP,\ I \ne K), \label{deepcorners}\\
p_K\cA p_*&=\Hom(U, Q_K) \otimes \Delta_K && (K \in \cP), \label{topcorners}\\
p_*\cA p_I &=0 && (I \in \cP).\label{backward}
\end{align}
The algebra $\cA$ is generated by the diagonal blocks, all maps $Q_I \to Q_{I+j}$ with $I, I+j \in \cP$ and the maps $H_* \to Q_{ij}$ of the form
\begin{equation}\label{difference}
u \otimes [x] \longmapsto (x_i-x_j)Tu, \qquad T \in \Hom(U, Q_{ij}), \quad ij \in E(\mathcal G).
\end{equation}
\end{prop}

\begin{proof}
Since $p_\sigma a'p_\tau \in \cA$ for every $a' \in \cA$, the blocks of $\cA$ vary independently. The diagonal blocks follow from~\eqref{diagonal}. The invariance of $G_2$ gives~\eqref{backward}, and that of $B_I$ in~\eqref{BIcoord} gives $p_K\cA p_I=0$ unless $I \subseteq K$.

For $K \in \cP$ and $i \notin K$, we have by~\eqref{BiCoord}
\[
(p_K\cA p_*)(U \otimes \C v_i) \subseteq p_KB_i=0.
\]
Since $\Delta_K$ is the annihilator of $\Span\{v_i:i \notin K\}$ in $D^\vee$, it follows that
\[
p_K\cA p_* \subseteq \Hom(U, Q_K) \otimes \Delta_K.
\]
In particular, $\Delta_{ij}=\C\delta_{ij}$ for every admissible pair $ij$.

Let $J=I+j$ be as in~\eqref{edge}. By~\eqref{ends}, choose $X \in \WW$ with $X_{J, I} \ne 0$ and lift it to $\xi \in \uu$ by~\eqref{Wlie}. As a Zariski closed linear subspace of $\End H$ containing $\rho(P_n)$, the algebra $\cA$ contains $\GG$ and hence $\uu$. Under~\eqref{split}, we have $p_J\xi|_{Q_I}=X_{J, I} \ne 0$, where $Q_i=U \otimes \C v_i$ for $I=\{i\}$. The adjacent blocks are therefore nonzero. By simplicity of the bimodules on the right over the corresponding diagonal blocks, we obtain
\[
\begin{aligned}
p_J\cA p_I &=\Hom(Q_I, Q_J) &&(I \in \cP),\\
p_{ij}\cA p_*&=\Hom(U, Q_{ij}) \otimes \C\delta_{ij} &&(I=\{i\}).
\end{aligned}
\]

For $I \subsetneq K$ in $\cP$, choose a chain $I=I_0 \subsetneq I_1 \subsetneq \cdots \subsetneq I_r=K$ adding one mark at a time. Since every $Q_{I_s}$ is nonzero by~\eqref{dimQ}, each rank-one map $Q_I \to Q_K$ factors through the intermediate quotients. Writing products for the linear spans of compositions, we have
\[
p_K\cA p_I \supseteq (p_K\cA p_{I_{r-1}}) \cdots(p_{I_1}\cA p_I)=\Hom(Q_I, Q_K).
\]
Likewise, for $|K|>2$,
\[
\begin{aligned}
p_K\cA p_*& \supseteq \sum_{\substack{i, j \in K\\i<j}}(p_K\cA p_{ij})(p_{ij}\cA p_*)\\
&=\Hom(U, Q_K) \otimes \sum_{\substack{i, j \in K\\i<j}} \C\delta_{ij}=\Hom(U, Q_K) \otimes \Delta_K.
\end{aligned}
\]
These products prove~\eqref{deepcorners} and~\eqref{topcorners} and show that the diagonal and adjacent blocks generate $\cA$.
\end{proof}

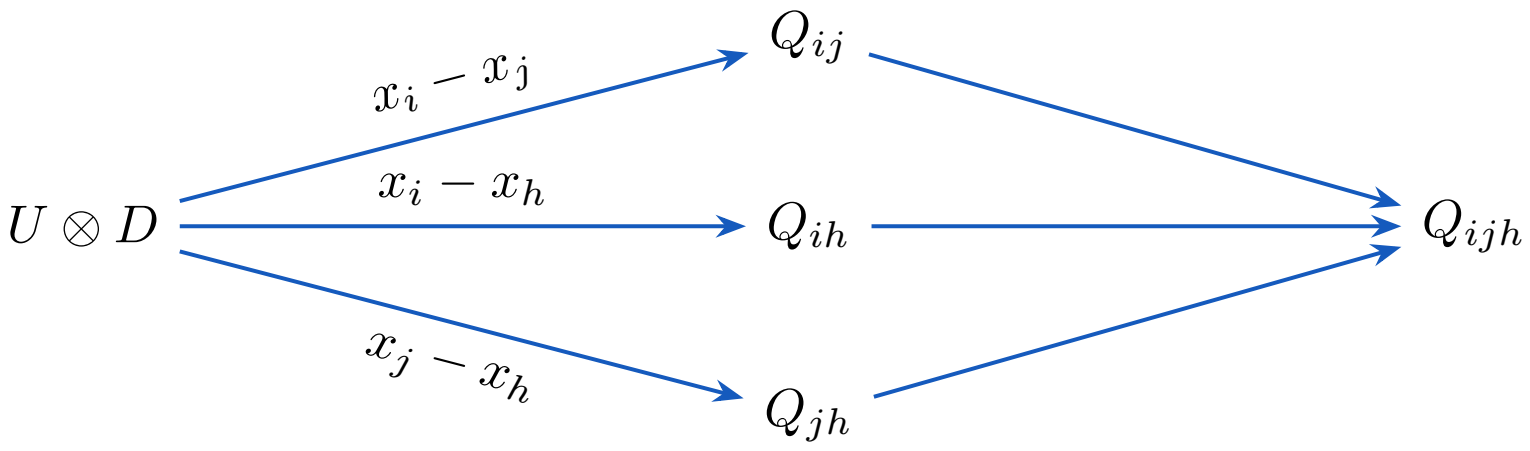
\begin{figure}[H]
\kzfigure
\begin{tikzpicture}[font=\small]
\node (u) at (0,0) {$U \otimes D$};
\node (a) at (4.8,1.25) {$Q_{ij}$};
\node (b) at (4.8,0) {$Q_{ih}$};
\node (c) at (4.8,-1.25) {$Q_{jh}$};
\node (t) at (9.2,0) {$Q_{ijh}$};
\draw[arr] (u)--node[sloped,above] {$x_i-x_j$} (a);
\draw[arr] (u)--node[above] {$x_i-x_h$} (b);
\draw[arr] (u)--node[sloped,below] {$x_j-x_h$} (c);
\foreach \p in {a,b,c} \draw[arr] (\p)--(t);
\end{tikzpicture}
\caption{Compositions through the three pair quotients span $\Hom(U, Q_{ijh}) \otimes \Delta_{ijh}$.}
\label{fig:corners}
\end{figure}

For example, the three paths to $Q_{ijh}$ in Figure~\ref{fig:corners} contribute only two independent differences, since $\delta_{ih}=\delta_{ij}+\delta_{jh}$.

\subsection{The submodule lattice and homomorphisms}\label{lattice}

\begin{proof}[Proof of~\eqref{pairs}]
We first determine the $P_n$-submodules $N_2$ of $G_2$. By the diagonal blocks in Proposition~\ref{algebra}, each $p_I N_2$ is either zero or $Q_I$. By~\eqref{deepcorners}, a sum of these summands is a submodule if and only if its set of labels $\cF$ is upper. In this case,~\eqref{BIcoord} gives
\[
N_2=\bigoplus_{I \in \cF} Q_I=\sum_{I \in \cF} B_I.
\]

Fix such an $N_2$ and $L \subseteq D$. Any $P_n$-equivariant lift $s:U \otimes L \to H/N_2$ of the inclusion into $H/G_2$ satisfies $p_*s=s$, since $p_*$ acts as the identity on $H/G_2$. In~\eqref{split}, the only possible lift is
\[
s_L\colon U \otimes L \longrightarrow H/N_2, \qquad u \otimes [x] \longmapsto u \otimes [x]+N_2.
\]
Among the generators of $\cA$ in Proposition~\ref{algebra}, it remains to check the maps~\eqref{difference} for $ij \notin \cF$. By~\eqref{KF},
\[
\begin{aligned}
s_L\text{ is }P_n\text{-equivariant}
& \quad \Longleftrightarrow \quad \delta_{ij}|_L=0 \quad\text{for every }ij \in E(\mathcal G_{\cF})\\
& \quad \Longleftrightarrow \quad L \subseteq K_{\cF}.
\end{aligned}
\]
Taking the inverse image of $s_L(U \otimes L)$ in $H$, we obtain the unique submodule satisfying~\eqref{pairs},
\begin{equation}\label{coordN}
N(\cF, L)=(U \otimes L) \oplus \bigoplus_{I \in \cF} Q_I.
\end{equation}
\end{proof}

Let $N=N(\cF, L)$ and $N'=N(\cF', L')$. By~\eqref{coordN},
\begin{equation}\label{dimN}
\begin{aligned}
\dim N &=b_{\cF}+w \dim L,\\
N \subseteq N'& \quad \Longleftrightarrow \quad \cF \subseteq \cF'\ \text{and}\ L \subseteq L',\\
N \cap N'&=N(\cF \cap \cF', L \cap L'),\\
N+N'&=N(\cF \cup \cF', L+L').
\end{aligned}
\end{equation}

\begin{prop}\label{hom}
Let $P\colon L \to L'$ be linear. For $I \in \cF \cap \cF'$ take $c_I \in \C$ and set $c_I=0$ otherwise. Then
\[
\varphi=
\begin{pmatrix}
1_U \otimes P & 0\\
0 &(\varphi_{J, I})_{J \in \cF',\,I \in \cF}
\end{pmatrix}, \qquad
\varphi_{J, I}=
\begin{cases}
c_I\,1_{Q_I},& J=I,\\
0,& J \ne I,
\end{cases}
\]
belongs to $\Hom_{P_n}(N, N')$ precisely when
\begin{align}
c_{I+j} &=c_I &&(I \in \cF,\ j \notin I,\ I+j \in \cP), \label{hom1}\\
\delta_{ij} \circ P &=c_{ij}\,\delta_{ij}|_L &&(ij \in E(\mathcal G)).\label{hom2}
\end{align}
This parametrization is one-to-one and onto. The matrix is invertible if and only if $\cF=\cF'$, $P$ is invertible and all $c_I$, $I \in \cF$, are nonzero.
\end{prop}

\begin{proof}
First commute with $p_*$ and the $p_I$, then with $\End U$ and the $\End Q_I$. This leaves exactly the matrix displayed above. For the two kinds of adjacent blocks in Proposition~\ref{algebra}, we have to equate
\[
\begin{array}{rcll}
c_{I+j}T &=& Tc_I &~~ (T\colon Q_I \to Q_{I+j},\ I \in \cF),\\
c_{ij}\delta_{ij}(x)Tu &=& \delta_{ij}(Px)Tu &~~ (T\colon U \to Q_{ij},\ x \in L,\ u \in U).
\end{array}
\]
For any nonzero $T$, the two rows reduce to~\eqref{hom1} and~\eqref{hom2}, respectively. These exhaust the generators in Proposition~\ref{algebra}.
\end{proof}

\subsection{Indecomposable summands of \texorpdfstring{$H$}{H}}\label{delete}

\begin{proof}[Conclusion of the proof of Theorem~\ref{mainC}]
Normalize $x_b=0$ in $D$, with $\ell_b=\min_{a \in A}\ell_a$. For $I \in \cP$, the vertices in $I \setminus \{b\}$ form a nonempty clique in $\mathcal G-b$, hence lie in a unique component $C$. Write
\[
D_C=\Span\{v_i:i \in C\}, \qquad \cP_C=\{I \in \cP:I \setminus \{b\} \subseteq C\}.
\]
By~\eqref{BiCoord},
\begin{equation}\label{hc}
\sum_{i \in C} B_i=(U \otimes D_C) \oplus \bigoplus_{I \in \cP_C} Q_I=N(\cP_C, D_C)=H_C.
\end{equation}
These summands exhaust the coordinates in~\eqref{split} without repetition. In particular, $\dim H_C=w|C|+b_{\cP_C}$.

It remains to show that any endomorphism $(P,(c_I)_{I \in \cP_C})$ of~\eqref{hc} is a scalar. We may assume $\cP_C \ne \varnothing$, for otherwise $H_C \simeq U$. As $\ell_b$ is the smallest of the $\ell_i$, all the pairs $ib$, $i \in C$, are edges of $\mathcal G$. By~\eqref{hom2} we have
\begin{equation}\label{edgeH}
P v_i=c_{ib}v_i \quad (i \in C), \qquad
\delta_{ij}P(v_i+v_j)=c_{ij}\delta_{ij}(v_i+v_j)=0 \quad (ij\text{ in }C).
\end{equation}
In particular $c_{ib}=c_{jb}$, and $c_{ij}=\delta_{ij}Pv_i=c_{ib}$. Since $C$ is connected, this proves our assertion for $P$ and all $c_I$ with $|I|=2$. For the other $I$ it follows by~\eqref{hom1}. This finishes the proof of~\eqref{KSintro}.
\end{proof}

Distinct components have disjoint $\cP_C$, so only the copies of $U$ can repeat by Proposition~\ref{hom}. By Krull--Schmidt, the multiset of isomorphism classes is independent of $b$.

For $k=4$ and $(m_1, m_2, m_3, m_\infty)=(1, 1, 2, 2)$, deleting $1$ removes the only edge, $12$. The three isolated vertices give
\[
H=B_2 \oplus B_3 \oplus B_\infty, \qquad B_3 \simeq B_\infty \simeq U.
\]
Yet $B_2=E_{\{2\}, 12}$ is not simple. By Proposition~\ref{mono}, the sequence $0 \to Q_{12} \to B_2 \to U\to0$ does not split.
\begin{cor}\label{indec}
For $n \ge 2$, order the cluster sizes as $\ell_{(1)} \le \cdots \le \ell_{(|A|)}$. Then
\[
H\text{ is indecomposable}\quad \Longleftrightarrow \quad
\ell_{(2)}+\ell_{(|A|)} \le k.
\]
\end{cor}

\begin{proof}
By~\eqref{KSintro}, $H$ is indecomposable if and only if $\mathcal G-b$ is connected. If $\ell_{(2)}+\ell_{(|A|)} \le k$, a vertex of size $\ell_{(2)}$ in $\mathcal G-b$ is adjacent to every other vertex. Otherwise, a vertex of size $\ell_{(|A|)}$ is isolated.
\end{proof}

For $n=1$, the graph $\mathcal G-b$ has a single vertex, so $H$ is indecomposable by~\eqref{KSintro}.
\subsection{Submodule varieties and isomorphism classes}\label{vargrass}

In the $31$-dimensional example below, a projective line of six-dimensional submodules contains only two isomorphism classes, whereas an affine line of $22$-dimensional submodules consists of pairwise nonisomorphic modules.

\begin{proof}[Proof of Theorem~\ref{mainD}\,(1)]
Theorem~\ref{mainC} and~\eqref{dimN} give the bijectivity of~\eqref{variety}. On each Grassmannian, this map is a morphism by~\eqref{coordN}, with closed image by projectivity. To recover $L$, fix $0 \ne \lambda \in U^\vee$ and consider
\[
\pi_\lambda:H \twoheadrightarrow H/G_2 \simeq U \otimes D
\xrightarrow {\ \lambda \otimes 1_D\ }D.
\]
By~\eqref{pairs}, $\pi_\lambda(N(\cF, L))=L$. On each of the disjoint closed images in~\eqref{variety}, the restriction $\pi_\lambda|_N$ has constant rank $l$, so $N \mapsto \pi_\lambda(N)$ is regular. Hence~\eqref{variety} is an isomorphism of varieties.
\end{proof}

Consider the example
\[
k=6, \qquad (m_1, m_2, m_3, m_4, m_\infty)=(1, 1, 1, 3, 4).
\]
The cluster sizes are $2, 2, 2, 4, 5$. Thus $\infty$ is isolated in $\mathcal G$, and $123$ is the only admissible triple. The Clebsch--Gordan rule gives $w=3$, and by~\eqref{dimQ},
\[
\dim Q_{12}=\dim Q_{13}=\dim Q_{23}=5, \qquad
\dim Q_{14}=\dim Q_{24}=\dim Q_{34}=\dim Q_{123}=1.
\]
Thus $\dim G_2=19$ and $\dim H=19+4\cdot3=31$ by~\eqref{introhead}. In~\eqref{BiCoord}, the six-dimensional space
\[
B_4=(U\otimes\C v_4)\oplus Q_{14}\oplus Q_{24}\oplus Q_{34}
\]
corresponds to $\cF=\{14,24,34\}$ and $L=\C v_4$. Deleting these edges leaves the triangle $123$ and the isolated vertices $4,\infty$, so $K_{\cF}=\Span\{v_4,v_\infty\}$. Since $6=b_{\cF}+3\dim L=3+3\dim L$, the component through $B_4$ in~\eqref{variety} is the line
\[
M_{[s:t]}=N\bigl(\cF,\C(sv_4+tv_\infty)\bigr),\qquad [s:t]\in\PP^1.
\]
For $s\ne0$ we can exhibit an automorphism of $H$ carrying $B_4$ to $M_{[s:t]}$. Since $B_\infty=U\otimes\C v_\infty$ by~\eqref{BiCoord}, the composite
\[
\phi\colon H\longrightarrow H/G_2\simeq U\otimes D\xrightarrow{1_U\otimes\delta_{41}}U\simeq B_\infty
\]
sends $u\otimes v_4$ to $u\otimes v_\infty$ and kills $G_2+B_\infty$. In particular, $\phi$ is a $P_n$-endomorphism of $H$ with $\phi^2=0$. Setting $s=1$, we get
\[
M_{[1:t]}=\{v+t\phi(v):v\in B_4\}=(1+t\phi)B_4,\qquad (1+t\phi)^{-1}=1-t\phi.
\]
At the remaining point, $M_{[0:1]}=B_\infty\oplus\rad B_4$ is semisimple, whereas $\rad B_4=Q_{14}\oplus Q_{24}\oplus Q_{34}\ne0$ by~\eqref{difference}.

The other components are points. Indeed, $b_{\cF}+3l=6$ and $\dim K_\varnothing=1$ leave two possibilities. For $l=0$, the upper sets are $\{ij, 123\}$ with $ij=12, 13, 23$. For $l=1$, we must choose three of $14, 24, 34, 123$. Apart from the choice giving the projective line, each such set has the form
\[
\cF_i=\{123\} \cup \{j4:1 \le j \le 3,\ j \ne i\}, \qquad K_{\cF_i}=\C v_\infty.
\]
Writing $Z_i=N(\cF_i, \C v_\infty)$ for $i=1, 2, 3$, we obtain
\[
\operatorname{Sub}_6(H) \simeq \PP^1 \sqcup \{B_{12}, B_{13}, B_{23}\} \sqcup \{Z_1, Z_2, Z_3\}.
\]

\begin{figure}[H]
\kzfigure
\begin{tikzpicture}[font=\small]
\fill[KZLightBlue!10] (0,0) circle (1.34);
\draw[KZBlue,line width=.9pt] (0,0) circle (1.34);
\draw[KZLightBlue,densely dashed] (-1.34,0) arc[start angle=180,end angle=0,x radius=1.34,y radius=.35];
\draw[KZBlue] (-1.34,0) arc[start angle=180,end angle=360,x radius=1.34,y radius=.35];
\draw[KZBlue,fill=white,line width=1pt] (0,1.34) circle (2.35pt);
\fill[KZBlue] (0,-1.34) circle (2.35pt) (0,-.35) circle (2.35pt);
\node[above=3pt] at (0,1.34) {$M_{[0:1]}$};
\node[below=3pt] at (0,-1.34) {$B_4=M_{[1:0]}$};
\node[above=2pt] at (0,-.35) {$M_{[1:1]}$};
\node at (2.65,0) {$\sqcup$};
\foreach \x/\p in {4/12,5.5/13,7/23}{
\fill[KZBlue] (\x,.73) circle (2.35pt);
\node[above=2pt] at (\x,.73) {$B_{\p}$};
}
\foreach \x/\p in {4/1,5.5/2,7/3}{
\fill[KZBlue] (\x,-.73) circle (2.35pt);
\node[below=2pt] at (\x,-.73) {$Z_{\p}$};
}
\end{tikzpicture}
\caption{The six-dimensional submodules of the $31$-dimensional module $H$. The sphere represents $\operatorname{Gr}(1, \Span\{v_4, v_\infty\}) \simeq \PP^1$. Every point except $M_{[0:1]}$ (open circle) gives a copy of $B_4$. The six points on the right are isolated.}\label{fig:grass}
\end{figure}
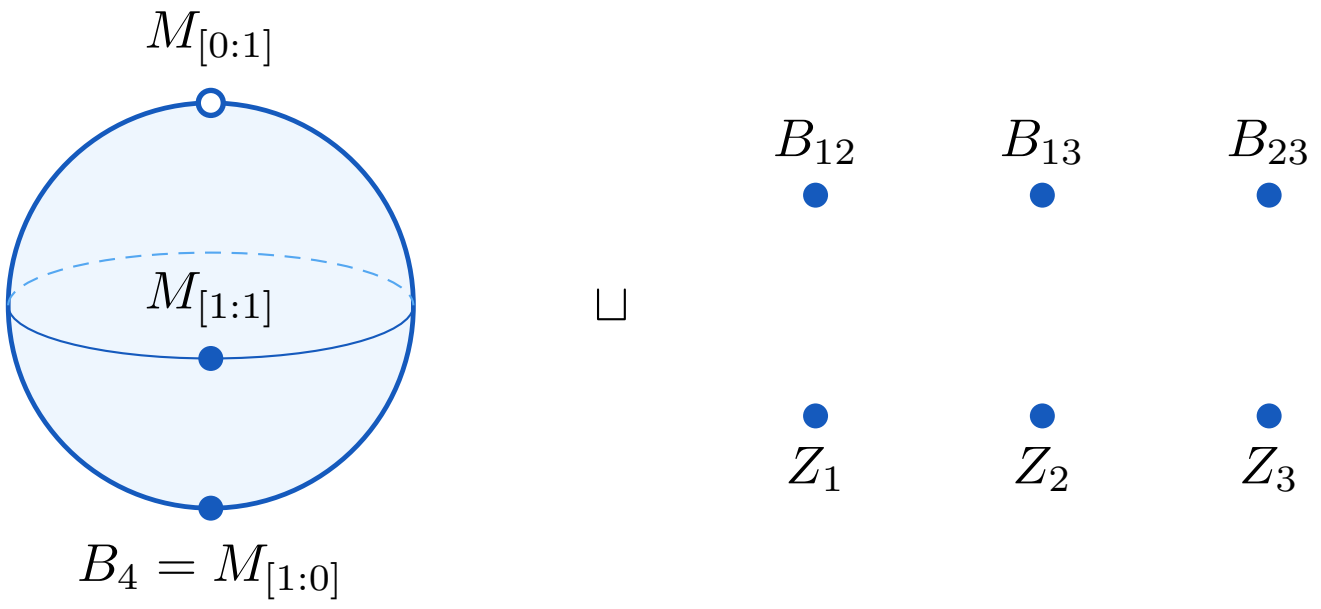

\begin{proof}[Proof of Theorem~\ref{mainD}\,(2)]
By Proposition~\ref{hom}, isomorphic submodules have the same upper set $\cF$. The map~\eqref{edgemap} has kernel $K_\varnothing$, which we denote by $D_0$. By~\eqref{hom1}, the scalars $c_I$ of a homomorphism $\varphi\colon N(\cF, L) \to N(\cF, L')$ are constant on each $T \in \mathcal T$, with common value $c_T$. In the decomposition
\[
\C^{E_{\cF}}=\bigoplus_{T \in \mathcal T} \C^{T \cap E_{\cF}}, \qquad C=\bigoplus_{T \in \mathcal T} c_T\,1_{\C^{T \cap E_{\cF}}},
\]
the equations~\eqref{hom2} take the form
\[
\partial_{\cF}P=C\partial_{\cF}|_L.
\]

Restricting $\partial_{\cF}$ to $L$, we obtain
\[
0 \longrightarrow L_0 \longrightarrow L \xrightarrow {\ \partial_{\cF}\ }W \longrightarrow 0, \qquad L_0=L \cap D_0, \quad W=\partial_{\cF}L.
\]
Use analogous notation for $L'$. Choosing linear sections of the two surjections, we identify $L \simeq W \oplus L_0$ and $L' \simeq W' \oplus L'_0$. In these coordinates, the equation $\partial_{\cF}P=C\partial_{\cF}|_L$ is equivalent to
\begin{equation}\label{fixedmatrix}
CW \subseteq W', \qquad
P=\begin{pmatrix}
C|_W & 0\\
M & P_0
\end{pmatrix}, \qquad
\begin{gathered}
M \in \Hom(W, L'_0),\\
P_0 \in \Hom(L_0, L'_0).
\end{gathered}
\end{equation}

By Proposition~\ref{hom} and~\eqref{fixedmatrix}, $\varphi$ is an isomorphism precisely when
\[
c \in (\C^\times)^{\mathcal T}, \qquad CW=W', \qquad
P_0:L_0 \xrightarrow {\sim}L'_0.
\]
These conditions are equivalent to equality of the invariants in~\eqref{orbits}.
\end{proof}

Returning to the $31$-dimensional example, for $N \supseteq G_2$ we have
\[
N=N(\cP, L), \qquad \dim N=19+3 \dim L.
\]
Thus the $22$-dimensional submodules containing $G_2$ are parametrized by $\operatorname{Gr}(1, D) \simeq \PP^3$. Consider the affine line
\[
x_t=[(0, 1, t,-1, 0)], \qquad N_t=N(\cP, \C x_t), \qquad t \in \C.
\]
The Hasse diagram of $\cP$ has four connected components
\[
\{12, 13, 23, 123\}, \qquad \{14\}, \qquad \{24\}, \qquad \{34\}.
\]
Grouping the edge coordinates by these components, we obtain
\begin{equation}\label{edgecoords}
\partial_{\cP}x_t=
\bigl(\underbrace{-1,-t, 1-t}_{12, 13, 23},
\underbrace{1}_{14},
\underbrace{2}_{24},
\underbrace{t+1}_{34}\bigr).
\end{equation}
The torus in~\eqref{orbits} acts on the first three coordinates by a common scalar. In particular,
\[
N_t \simeq N_{t'} \quad \Longrightarrow \quad
t=\frac{\delta_{13}(x_t)}{\delta_{12}(x_t)}=\frac{\delta_{13}(x_{t'})}{\delta_{12}(x_{t'})}=t'.
\]
Thus the $N_t$ are pairwise nonisomorphic.

\subsection{Indecomposable submodules and direct summands}\label{decomp}

\subsubsection{Decomposition of an arbitrary submodule}\label{anysub}

For the family $N_t$ of Section~\ref{vargrass}, we have $L_0=0$ and $W=\C\partial_{\cP}x_t$. Since $\delta_{12}(x_t)=-1$, the condition $CW \subseteq W$ in~\eqref{fixedmatrix} amounts to $C\partial_{\cP}x_t=c_{12}\partial_{\cP}x_t$. By~\eqref{edgecoords},
\[
c_{12}=c_{13}=c_{23}=c_{123}=c_{14}=c_{24}, \qquad
(t+1)(c_{34}-c_{12})=0.
\]
Hence
\[
\End_{P_n}N_t \simeq
\begin{cases}
\C,& t \ne -1,\\
\C \oplus \C,& t=-1.
\end{cases}
\]
At $t=-1$, taking $c_{34}=1$ and $c_{12}=0$ gives the projection onto $Q_{34}$. The decomposition into indecomposables is
\[
N_{-1}=N\bigl(\cP \setminus \{34\}, \C x_{-1}\bigr) \oplus Q_{34},
\]
with summands of dimensions $21$ and $1$, respectively.

The coordinates $13$ and $23$ also vanish at $t=0$ and $t=1$, respectively. Both pairs, however, belong to the same component of the Hasse diagram as $12$, whereas $34$ forms a component by itself.

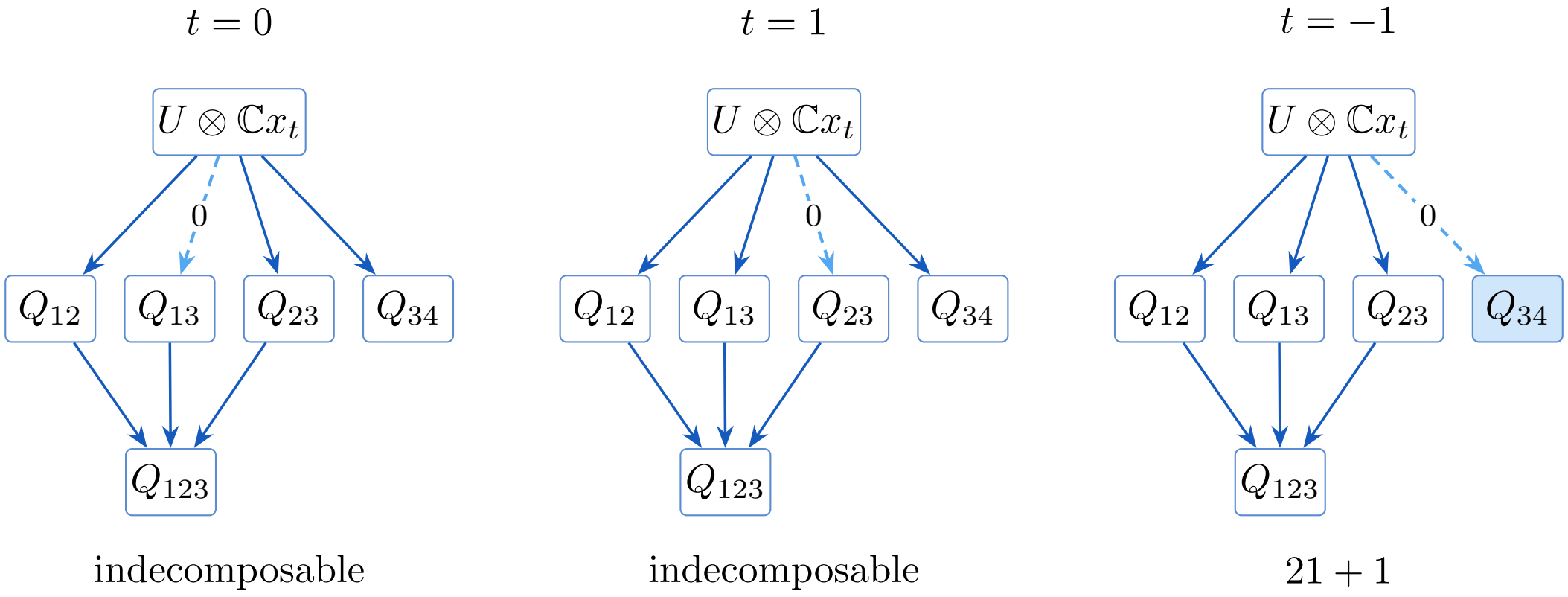
\begin{figure}[H]
\kzfigure
\begin{tikzpicture}[font=\small,text=black,
box/.style={draw=KZBlue!70,fill=white,rounded corners=1.6pt,minimum width=8mm,minimum height=5.9mm,inner sep=1pt},
live/.style={arr,line width=.66pt},
lost/.style={arr,draw=KZLightBlue,densely dashed,line width=.8pt}]
\foreach \j/\tval/\gone/\qfill/\result in {0/0/2/white/indecomposable,1/1/3/white/indecomposable,2/{-1}/4/{KZLightBlue!28}/{$21+1$}}{
  \begin{scope}[xshift={\j*4.93cm}]
    \node at (0,0.89) {$t=\tval$};
    \node[box] (u) at (0,0) {$U \otimes \C x_t$};
    \node[box] (z) at (-.52,-3.2) {$Q_{123}$};
    \foreach \i/\lab/\bg in {1/12/white,2/13/white,3/23/white,4/34/\qfill}{
      \node[box,fill=\bg] (v) at ({(\i-2.5)*1.06},-1.66) {$Q_{\lab}$};
      \ifnum\i=\gone
        \draw[lost] (u) -- node[fill=white,inner sep=1pt,text=black,font=\scriptsize] {$0$} (v);
      \else
        \draw[live] (u) -- (v);
      \fi
      \ifnum\i<4
        \draw[live] (v) -- (z);
      \fi
    }
    \node at (0,-4) {\result};
  \end{scope}
}
\end{tikzpicture}
\caption{The dashed arrow vanishes at the indicated value of $t$. The arrows to $Q_{14}$ and $Q_{24}$, omitted here, never vanish. Only at $t=-1$ does $Q_{34}$ split off.}
\label{fig:threezeros}
\end{figure}

For an arbitrary submodule $N=N(\cF, L)$, consider the algebra of scalar tuples in~\eqref{fixedmatrix} with $L'=L$,
\[
\mathcal D(W)=\{c=(c_T)_{T \in \mathcal T} \in \C^{\mathcal T}:CW \subseteq W\}.
\]
Define an equivalence relation on $\mathcal T$ by
\begin{equation}\label{scalarlink}
T \sim T'\quad \Longleftrightarrow \quad c_T=c_{T'} \quad\text{for all }c \in \mathcal D(W).
\end{equation}

Choose a basis $d_\nu$ of $W^\vee$ among the restricted edge coordinates $d_{ij}$, and let $T_\nu$ be the component containing the pair corresponding to $d_\nu$. For $ij \in T \cap E_{\cF}$, write
\[
d_{ij}=\sum_\nu a_{ij, \nu}d_\nu.
\]
In these coordinates, $CW \subseteq W$ amounts to
\[
c_T\sum_\nu a_{ij, \nu}d_\nu=\sum_\nu a_{ij, \nu}c_{T_\nu}d_\nu,
\]
or equivalently,
\[
a_{ij, \nu} \ne 0 \quad \Longrightarrow \quad c_T=c_{T_\nu}.
\]
These equalities generate~\eqref{scalarlink}. In particular, if all the edge coordinates in $T$ vanish on $W$, or if $T$ contains no pairs, then $T$ alone forms an equivalence class.

Writing $\mathbf 1_{\mathcal B}$ for the characteristic function of a class $\mathcal B$, we have
\[
\mathcal D(W)=\bigoplus_{\mathcal B} \C\mathbf 1_{\mathcal B}.
\]
Fix a linear section $\sigma\colon W \to L$ of $\partial_{\cF}|_L$. For each $\mathcal B$, set
\[
\cF_{\mathcal B}=\bigcup_{T \in \mathcal B} T, \qquad
W_{\mathcal B}=W \cap \C^{E_{\cF_{\mathcal B}}}, \qquad
L_{\mathcal B}=\sigma(W_{\mathcal B}),
\]
where the edge coordinates are extended by zero outside $\cF_{\mathcal B}$.

\begin{cor}\label{anyks}
For any basis $\mathcal E_0$ of $L_0$, the decomposition of $N$ into indecomposables is
\begin{equation}\label{anysum}
N=\bigoplus_{x \in \mathcal E_0} (U \otimes \C x) \oplus \bigoplus_{\mathcal B} N(\cF_{\mathcal B}, L_{\mathcal B}),
\end{equation}
and
\[
\End_{P_n}N(\cF_{\mathcal B}, L_{\mathcal B})=\C.
\]
\end{cor}

\begin{proof}
Since $\mathbf 1_{\mathcal B} \in \mathcal D(W)$, we have
\[
W=\bigoplus_{\mathcal B} W_{\mathcal B}, \qquad
L=L_0 \oplus \bigoplus_{\mathcal B} L_{\mathcal B}.
\]
Moreover, $L_{\mathcal B} \subseteq K_{\cF_{\mathcal B}}$ by~\eqref{KF}. Thus~\eqref{anysum} follows from~\eqref{coordN}.

In~\eqref{fixedmatrix}, take $c=\mathbf 1_{\mathcal B}$ and $M=P_0=0$. The resulting projection $e_{\mathcal B}$ has image $N(\cF_{\mathcal B}, L_{\mathcal B})$. Write $\pi_{\mathcal B}$ for the projection of $W$ onto $W_{\mathcal B}$. For $\varphi \in \End_{P_n}N$, the common scalar $c_{\mathcal B}$ on the $Q_I$, $I \in \cF_{\mathcal B}$, also satisfies
\[
\pi_{\mathcal B}(C|_W)\pi_{\mathcal B}=c_{\mathcal B}\pi_{\mathcal B}.
\]
Multiplying the blocks in~\eqref{fixedmatrix} gives $e_{\mathcal B}\varphi e_{\mathcal B}=c_{\mathcal B}e_{\mathcal B}$, whence
\[
\End_{P_n}(e_{\mathcal B}N) \simeq e_{\mathcal B}(\End_{P_n}N)e_{\mathcal B}=\C e_{\mathcal B}.\qedhere
\]
\end{proof}

\begin{proof}[Proof of Theorem~\ref{mainD}\,(3)]
The summands in~\eqref{anysum} have endomorphism algebra $\C$ by Schur's lemma and Corollary~\ref{anyks}. If $N$ is indecomposable, there is just one summand.
\end{proof}

\subsubsection{Direct summands of \texorpdfstring{$H$}{H}}\label{idempotents}

Return to the coordinates $x_b=0$ of Section~\ref{delete}, with $\ell_b$ minimal. Put
\[
\mathfrak C=\{C \in \pi_0(\mathcal G-b):\cP_C \ne \varnothing\}, \qquad
D_+=\bigoplus_{C \in \mathfrak C} D_C.
\]
If $i \ne b$ has a neighbor $j$, then $\ell_i+\ell_b \le \ell_i+\ell_j \le k$. The equations $\delta_{ib}(x)=x_i=0$ on the nonisolated vertices $i \ne b$ therefore cut out $D_0$, giving
\[
D_0=K_\varnothing=\bigoplus_{C \notin \mathfrak C} D_C, \qquad
D=D_+\oplus D_0, \qquad
\partial_{\cP}|_{D_+}:D_+\xrightarrow {\sim}W=\partial_{\cP}D.
\]
For $H=N(\cP, D)$, we may therefore take $L_0=D_0$ and identify $W$ with $D_+$ in~\eqref{fixedmatrix}.

For $C\in\mathfrak C$ let $e_C$ denote the projection onto $H_C$. In the notation of Proposition~\ref{hom},~\eqref{KSintro} and~\eqref{hc} give
\[
\varphi=(P,(c_I)),\qquad e_C\varphi e_C=\lambda_C e_C,\qquad
c_I=\lambda_C\quad(I\in\cP_C).
\]
Consequently $\varphi-\sum_C\lambda_C e_C=(P',0)$. The only equations left for $P'$ are
\[
\delta_{ij}P'=0\quad(ij\in E(\mathcal G))\quad\Longleftrightarrow\quad P'\in\Hom(D,D_0).
\]

\begin{prop}\label{EndH}
The map $\End_{P_n}H \to \End D$ induced by $H/G_2 \simeq U \otimes D$ is injective. Its image consists of the matrices
\begin{equation}\label{endform}
P=\begin{pmatrix}
\bigoplus_{C \in \mathfrak C} \lambda_C\,1_{D_C} & 0\\
M & P_0
\end{pmatrix}, \qquad
\lambda_C \in \C, \quad M \in \Hom(D_+,D_0), \quad P_0 \in \End D_0.
\end{equation}
The scalar on $Q_I$ is $\lambda_C$ for $I \in \cP_C$.
\end{prop}

\begin{proof}
The two terms $\sum_C\lambda_C e_C$ and $(P',0)$ give the two rows of~\eqref{endform}. For $i\in I\setminus\{b\}$, $I\in\cP_C$, we recover
\[
c_I=\lambda_C=\delta_{ib}P v_i.\qedhere
\]
\end{proof}

The idempotents in~\eqref{endform} satisfy
\[
\pi^2=\pi,\quad M\pi+P_0M=M,\quad P_0^2=P_0,\qquad
\pi=\bigoplus_C\lambda_C 1_{D_C}.
\]

\begin{cor}\label{directcriterion}
A submodule $N(\cF,L)$ is a direct summand of $H$ precisely when, for some $\mathfrak S\subseteq\mathfrak C$,
\begin{equation}\label{summands}
\cF=\cP_{\mathfrak S}:=\bigcup_{C\in\mathfrak S}\cP_C,\qquad
\pr_{D_+}L=D_{\mathfrak S}:=\bigoplus_{C\in\mathfrak S}D_C.
\end{equation}
\end{cor}

\begin{proof}
For a projection onto $N(\cF,L)$, set $\mathfrak S=\{C:\lambda_C=1\}$. The action on $G_2$ gives $\cF=\cP_{\mathfrak S}$ and the first row gives $\pr_{D_+}L=D_{\mathfrak S}$.

Conversely, given~\eqref{summands}, let $\pi$ be the coordinate projection onto $D_{\mathfrak S}$ and project $D_0$ onto $L_0=L \cap D_0$ by $P_0$. For $x \in D_{\mathfrak S}$, there is a unique $Mx \in \ker P_0$ with $x+Mx \in L$. Then
\[
P=\begin{pmatrix}\pi & 0\\M\pi & P_0\end{pmatrix}, \qquad
P^2=P, \qquad
\im P=L_0 \oplus \underbrace{\{x+Mx:x \in D_{\mathfrak S}\}}_{\Gamma(M)}=L.
\]
By~\eqref{endform}, this is the matrix of a projection onto $N(\cF, L)$.
\end{proof}

Writing $L_0$ as a sum of lines, we obtain
\[
N(\cF, L)=(U \otimes L_0) \oplus \bigoplus_{C \in \mathfrak S} N(\cP_C, \Gamma(M|_{D_C})).
\]
The indecomposable direct summands of $H$ are therefore
\[
U \otimes \C y \quad (0 \ne y \in D_0), \qquad
N(\cP_C, \Gamma(M)) \quad (C \in \mathfrak C,\ M\colon D_C \to D_0).
\]
On the latter, projection onto $H_C$ gives an isomorphism by~\eqref{hc}.

Return to the example of Section~\ref{vargrass}. For $b=1$, the components are $\{2, 3, 4\}$ and $\{\infty\}$. Hence
\[
H=\underbrace{(B_2+B_3+B_4)}_{\dim=28} \oplus \underbrace{B_\infty}_{\dim=3}, \qquad D_+=\C v_2+\C v_3+\C v_4, \quad D_0=\C v_\infty.
\]
The complements to $B_\infty$ are parametrized by $Mv_i=a_i v_\infty$, $i=2, 3, 4$. Only $a_4$ enters the intersection with $B_4+B_\infty$. Indeed, by~\eqref{dimN},
\[
N(\cP, \Gamma(M)) \cap (B_4+B_\infty)=N\bigl(\{14, 24, 34\}, \C(v_4+a_4v_\infty)\bigr)=M_{[1:a_4]}.
\]
These intersections fill the chart $s \ne 0$ of the projective line in Figure~\ref{fig:grass}.

\begin{figure}[H]
\kzfigure
\begin{tikzpicture}[font=\small,text=black,
pt/.style={circle,inner sep=0pt,minimum size=6mm,draw=KZBlue,fill=white},
ed/.style={line width=.9pt,draw=KZBlue}]
\foreach \s in {0,7}{
  \begin{scope}[xshift=\s cm]
    \coordinate (c4) at (-2.35,0);
    \coordinate (c1) at (-.85,0);
    \coordinate (c2) at (2.1,1.16);
    \coordinate (c3) at (2.1,-1.16);
    \coordinate (ci) at (.55,0);
    \draw[ed] (c2)--(c3)--(ci)--cycle;
    \ifnum\s=0
      \draw[ed,draw=KZLightBlue,line width=1.15pt] (c4)--(c1);
      \draw[ed] (c2)--(c1)--(c3) (c1)--(ci);
      \node[pt] at (c1) {$1$};
      \node at (0,-1.95) {$\mathcal G$};
    \else
      \node at (-2.35,-1.95) {$B_4$};
      \node at (1.35,-1.95) {$B_2+B_3+B_\infty$};
    \fi
    \node[pt,fill=KZLightBlue!24] at (c4) {$4$};
    \node[pt] at (c2) {$2$};
    \node[pt] at (c3) {$3$};
    \node[pt] at (ci) {$\infty$};
  \end{scope}
}
\draw[arr] (2.82,0)--node[above] {delete $1$} (4.05,0);
\end{tikzpicture}
\caption{Deleting $1$ removes the edge $14$ from the graph. The summand $B_4$ still contains $Q_{14}$.}
\label{fig:isolated}
\end{figure}
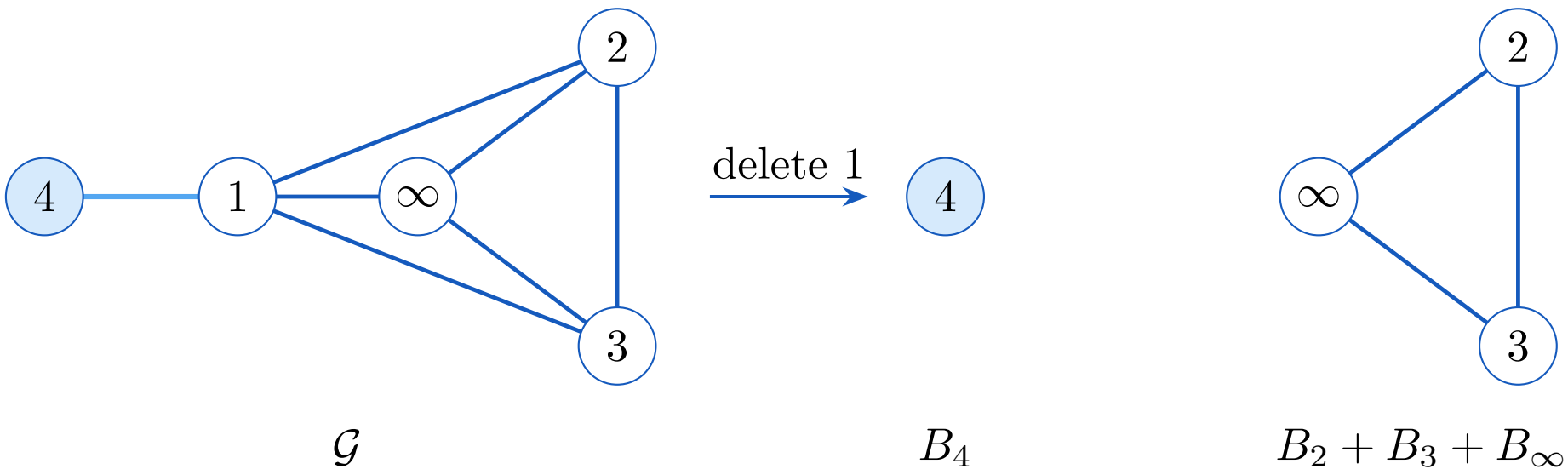

Now let
\[
k=7, \qquad (m_1, m_2, m_3, m_4, m_\infty)=(1, 2, 2, 4, 3).
\]
The cluster sizes are $2, 3, 3, 5, 4$. Since $5+2 \le 7<5+3$, the only neighbor of $4$ is $1$. Deleting $1$ leaves the triangle on $\{2, 3, \infty\}$ and the isolated vertex $4$ (Figure~\ref{fig:isolated}).

Here $D_0=0$, and~\eqref{endform} gives $\End_{P_n}H \simeq \C \oplus \C$. Thus $B_4$ and $B_2+B_3+B_\infty$ are the only nonzero proper direct summands of $H$. Since $B_4=E_{\{4\}, 14}$, the nonsplit sequence~\eqref{edge} reads
\[
0 \longrightarrow Q_{14} \longrightarrow B_4 \longrightarrow U \longrightarrow 0.
\]
The Clebsch--Gordan rule gives $w=5$, and $t_{14}=0$ gives $\dim Q_{14}=1$. Summing~\eqref{dimQ} over the seven edges, we obtain $\dim G_2=21$. Hence
\[
H=B_4 \oplus (B_2+B_3+B_\infty), \qquad 41=6+35.
\]
\subsection{The socle filtration and Loewy length}\label{socsec}

\begin{cor}\label{length}
Let $r=\max\{|I|:t_I \ge 0\}$. Under the hypotheses of Theorem~\ref{mainC}, the Loewy length of $H$ is $r$. If, in addition,~\eqref{comparison} holds, then the nilpotency class of $R$ is $r-1$.
\end{cor}

\begin{proof}
By Propositions~\ref{pieces} and~\ref{mono}, we have
\[
\rad^{r-1}H=G_r \ne 0, \qquad \rad^rH=G_{r+1}=0.
\]
Under~\eqref{comparison}, the faithful action of $R$ on $H$ gives, for $d \ge 1$,
\[
\gamma_dR=1 \quad \Longleftrightarrow \quad G_{d+1}=0 \quad \Longleftrightarrow \quad d \ge r.\qedhere
\]
\end{proof}

Let $N=N(\cF, L) \subsetneq N'=N(\cF', L')$. If $\cF'=\cF$, then $N'/N \simeq U \otimes (L'/L)$ by~\eqref{coordN}, so $N'/N$ is simple precisely when $\dim(L'/L)=1$. If $\cF'\ne \cF$, choose $I$ maximal in $\cF' \setminus \cF$. Since $\cF'$ is upper, $I$ is maximal in $\cP \setminus \cF$, and
\[
N \subsetneq N(\cF \cup \{I\}, L) \subseteq N'.
\]
By~\eqref{coordN} and Proposition~\ref{algebra}, the simple submodules of $H/N$ are therefore
\[
\begin{aligned}
N(\cF \cup \{I\}, L)/N & \simeq Q_I &&(I \in \max(\cP \setminus \cF)),\\
N(\cF, L+\C x)/N & \simeq U &&(x \in K_{\cF} \setminus L).
\end{aligned}
\]
Taking their sum in~\eqref{dimN}, we obtain
\[
\soc(H/N)=N\bigl(\cF \cup \max(\cP \setminus \cF), K_{\cF}\bigr)/N.
\]
For $N=0$, this gives
\[
\soc H=(U \otimes D_0) \oplus \bigoplus_{I \in \max \cP} Q_I.
\]

For $I \in \cP$ and $a \ge 0$, set
\[
h(I)=\max_{\substack{J \in \cP\\ I \subseteq J}}(|J|-|I|), \qquad
\cF_a=\{I \in \cP:h(I)<a\}.
\]
A chain from $I$ to $J$ can be refined by adding one mark at a time. Thus the maximal elements left after removing $\cF_{a-1}$ are precisely the labels of height $a-1$. Iterating the formula for $\soc(H/N)$, starting with $\soc^0H=0$, gives
\begin{equation}\label{socformula}
\soc^aH=N(\cF_a, K_{\cF_{a-1}}) \qquad (a \ge 1).
\end{equation}

\begin{cor}\label{socreverse}
Let $r=\max\{|I|:t_I \ge 0\} \ge 2$ be the Loewy length of $H$ as in Corollary~\ref{length}. Then
\[
\soc^aH=\rad^{r-a}H \qquad (0 \le a \le r)
\]
if and only if $\mathcal G$ is connected and every maximal element of $\cP$ has cardinality $r$.
\end{cor}

\begin{proof}
By Proposition~\ref{mono}, $\rad^sH=G_{s+1}$. For $1 \le a<r$, we have by~\eqref{BIcoord}
\[
\rad^{r-a}H=G_{r-a+1}=N\bigl(\{I \in \cP:|I|>r-a\}, 0\bigr).
\]
For $a=1$, comparison with~\eqref{socformula} forces $D_0=0$ and $\max \cP=\{I \in \cP:|I|=r\}$. The first condition is connectivity by~\eqref{KF}. Conversely, these two conditions give
\[
h(I)=r-|I|, \quad \cF_a=\{I \in \cP:|I|>r-a\}, \quad
K_{\cF_{a-1}}=K_\varnothing=0 \qquad (1 \le a<r),
\]
since $\cF_{a-1}$ contains no pair. This proves the equalities by~\eqref{socformula}, including the endpoints by Corollary~\ref{length}.
\end{proof}

For instance, Figure~\ref{fig:isolated} has $r=2$ and $\soc H=G_2$, even though $H$ is decomposable. In contrast, the $31$-dimensional example of Figure~\ref{fig:grass} has maximal labels of two sizes,
\[
\cF_1=\{14, 24, 34, 123\}, \qquad \cF_2=\cP.
\]
Removing the edges in $\cF_1$ leaves the triangle $123$ and two isolated vertices. Substituting $D_0=\C v_\infty$ and $K_{\cF_1}=\Span\{v_4, v_\infty\}$ into~\eqref{socformula} gives
\[
\soc H=M_{[0:1]} \oplus Q_{123}, \qquad \soc^2H=G_2+B_4+B_\infty.
\]
Thus $\soc^2H$ contains the entire family $M_{[s:t]}$, while only $M_{[0:1]}$ lies in $\soc H$. By~\eqref{dimN},
\[
\bigl(\dim\soc^a H\bigr)_{a=0}^3=(0, 7, 25, 31), \qquad
\bigl(\dim \rad^a H\bigr)_{a=0}^3=(31, 19, 1, 0).
\]
For each $d \ge 1$, take $k=2d+2$, $n=4d+1$ and $m_a=1$ for all $a \in A$. Then $t_I=2(d+1-|I|)$, so
\[
r=d+1, \qquad \max \cP=\{I \subseteq A:|I|=d+1\}.
\]
Since $\mathcal G$ is complete,~\eqref{KSintro} and Corollary~\ref{socreverse} give
\[
\End_{P_n}H=\C, \qquad \soc^aH=\rad^{d+1-a}H \qquad (0 \le a \le d+1).
\]
Each of the $\binom{4d+2}{d+1}$ maximal labels contributes one dimension to $\soc H=G_{d+1}$ by~\eqref{dimQ}. Under the fourfold comparison, $R$ has nilpotency class $d$ by Corollary~\ref{length}.

\medskip
\section{Partially integral weights and the proof of Theorem E}\label{partialsec}

Fix $1/\kappa \in \C \setminus \Q$. For $k=6$, consider the weights
\[
(m_1, m_2, m_3, m_4, m_\infty)=(1, 1, 1, 3+u, 4-u).
\]
At $u=0$, we recover the example of Figure~\ref{fig:grass}. The orders of the master function for the collisions of four variables at $z_4$ and five at $\infty$ are
\[
4(4-4-u)=-4u, \qquad 5(5-5+u)=5u.
\]
For generic $u$, the projective line disappears and only three of the six isolated points remain,
\[
\operatorname{Sub}_6(H)=\{B_{12}, B_{13}, B_{23}\}.
\]

\subsection{The collision and Leray filtrations}\label{freecollision}

In the notation of Section~\ref{introE}, impose
\begin{equation}\label{freeG}
\frac{s(s-m_i-1)}{\kappa} \notin \Z \qquad (i \in F,\ 1 \le s \le k).
\end{equation}
This removes the hyperplanes $m_i=s-1-\kappa l/s$, $l \in \Z$, from $\mathcal M_F$. Since $q$ has infinite order, the only components of $\Delta_0$ are $\Delta_{j, C_j}$ with $j \in J$, $|C_j|=\ell_j$. In general we need two distinct indices $a, b \in F$, one for solving $e\xi=0$ and the other for the pole. If $b \ne \infty$, the bases for the two choices of pole are products of a translation line with $\Conf_{n-1}(\C^\times)$. Indeed, modulo translations the coordinate change is
\[
(z_i-z_b)_{i \ne b, \infty} \longmapsto ((z_i-z_b)^{-1})_{i \ne b, \infty}, \qquad w_\infty=0.
\]
Hence it induces an isomorphism on $\pi_1$. The collision strata and $W$ correspond under this change.

To compare the unipotent radicals, denote the scalar twist in the remark after Proposition~\ref{pieces} by $\chi$. For $R'=R_u(\overline{(\rho, \chi)(P_n)}^{\,\mathrm{Zar}})$ we have
\[
R=\{g:(g, c) \in R'\}=\{cg:(g, c) \in R'\}=R_u(\overline{(\chi \rho)(P_n)}^{\,\mathrm{Zar}}).
\]
The outer equalities follow by passage to the quotient groups, the middle one from $c=1$ on $R'$.

To eliminate the factor at $a$, write $A'=A \setminus \{b\}$, $A''=A'\setminus \{a\}$, $Y=\bigotimes_{i \in A''} V_{m_i}$ and $\mu=-m_b-2$. By~\eqref{aomoto} and the recursion preceding~\eqref{Ta},
\[
H \xrightarrow [\sim]{\ \Per_z\ }\Sing_\mu(V_{m_a} \otimes Y) \xrightarrow [\sim]{\ \pr_0\ }Y[k], \qquad
\dim H=\binom{n+k-2}{k}.
\]
In fact,~\eqref{freeG} gives $m_a \notin \{0, \ldots, k-1\}$, so for $y \in Y[k]$ we have
\[
\pr_0^{-1}y=\sum_{r=0}^k\frac{(-1)^rf_a^rv_{m_a} \otimes e_Y^ry}{r!\,m_a(m_a-1) \cdots(m_a-r+1)}.
\]

\begin{lem}\label{freeempty}
Condition~\eqref{freeG} suffices for Theorem~\ref{mainE}\,(1). Under $\pr_0\Per_z$, for $I \subseteq J$ with $t_I \ge 0$,
\begin{equation}\label{freedim}
B_I=g_IY[t_I], \qquad
\dim Q_I=[x^{t_I}](1-x)^{2-|F|-|I|}\prod_{j \in J \setminus I} (1+x+\cdots+x^{m_j}).
\end{equation}
\end{lem}

\begin{proof}
In~\eqref{factor}, the outside period calculation still applies in degree $t_I$. Indeed, neither $m_a$ nor $m_b$ changes under reflection at $I$, and the new orders $s(s+\ell_j)$ for $j \in I$ are positive integers. Since $\pr_0$ commutes with $g_I$, Proposition~\ref{tubemodel} gives
\[
v_{\boldsymbol d}=f^{\boldsymbol d}v_Y \in B_I \quad \Longleftrightarrow \quad g_I \mid f^{\boldsymbol d} \quad \Longleftrightarrow \quad I \subseteq I(\boldsymbol d) :=\{j \in J:d_j \ge \ell_j\}.
\]
For $k=6$ and $J=\{1, 2, 3\}$, consider the two exponent vectors
\[
\begin{array}{c|c|c}
\boldsymbol d & v_{\boldsymbol d} & I(\boldsymbol d)\\ \hline
(4, 1, 1) & f_1^4f_2f_3v_Y & \{1\}\\
(2, 2, 2) & f_1^2f_2^2f_3^2v_Y & \{1, 2, 3\}.
\end{array}
\]
Both monomials occur in $B_1$, only the first in the basis of $Q_1$. In fact, if $S_I$ denotes the span of the monomials of exact label $I$, then
\begin{equation}\label{freecoords}
B_I=\bigoplus_{K \supseteq I} S_K, \qquad H=\bigoplus_{I \subseteq J} S_I, \qquad G_p=\bigoplus_{|I| \ge p} S_I.
\end{equation}
Thus $S_I \simeq Q_I$ as vector spaces. By~\eqref{ef}, $\pr_0^{-1}$ preserves exact labels. Passing to the quotients in~\eqref{bgg}, we obtain an isomorphism of residue modules
\begin{equation}\label{freeblock}
Q_I \simeq \Sing_\mu\left(\bigotimes_{j \in I} V_{-m_j-2} \otimes \bigotimes_{j \in J \setminus I} L_{m_j} \otimes \bigotimes_{i \in F \setminus \{b\}}V_{m_i}\right).
\end{equation}
After removing $g_I$ we must distribute $t_I$ powers among $|F|-2+|I|$ unrestricted positions and the positions $j \in J \setminus I$ of capacities $m_j$. This is~\eqref{freedim}. The only possible obstruction is
\[
|F|-2+|I|=0, \qquad k>\sum_{j \in J} m_j,
\]
precisely the case $I=\varnothing$, $d_0=1$. Thus $H=G_{d_0}$.

For $p \ge 1$, use $\eta \circ \pr_0$ as the lift of $\eta \in G_p^\perp$ in the proof of Lemma~\ref{strict}. We have
\[
\Res_I\bigl(\eta(\pr_0\omega)\bigr)=0 \qquad (|I|=p)
\]
by~\eqref{formshape} and $\eta(g_IY[t_I])=0$. Thus $G_p^\perp=W_{k+p-1}T$, also for $p=0$ since $W_{k-1}T=0$. Dualizing gives the assertion.
\end{proof}

For $k=6$, let two weights in $(1, 1, 1, 3, 4)$ vary with their sum fixed. Under~\eqref{freeG}, $\dim H=\binom86=28$ in both cases below, but~\eqref{freedim} gives
\[
\dim(H/G_1)=\begin{cases}
{[x^6]}(1+x)^3=0,& J=\{1, 2, 3\},\\
{[x^6]}(1+x)^2(1+x+\cdots+x^4)=1,& J=\{1, 2, \infty\}.
\end{cases}
\]
In the first case, $\dim Q_i=4$, $\dim Q_{ij}=5$ and $\dim Q_{123}=1$. The only upper sets of total dimension six are $\{ij, 123\}$. To prove that $B_{12}, B_{13}, B_{23}$ exhaust the six-dimensional submodules for generic $u$, we compute the monodromy algebra in the basis $v_{\boldsymbol d}$.
\subsection{The monodromy algebra at an integral point}\label{freeintegral}

For $n=1$, we have $J=\varnothing$ and $H=0$. Assume $n \ge 2$. In the PBW basis $v_{\boldsymbol d}=f^{\boldsymbol d}v_Y$ of Lemma~\ref{freeempty}, let $\rho_m$ denote the monodromy. By~\eqref{freecoords}, the algebra preserving all the $B_I$ has basis $E_{\boldsymbol c, \boldsymbol d}$ with $I(\boldsymbol d) \subseteq I(\boldsymbol c)$. Thus
\begin{equation}\label{freealgebra}
\cA(m)=\Span_\C\rho_m(P_n) \subseteq \mathcal B_J :=\bigoplus_{\substack{I, K \in \cP_J\\ I \subseteq K}} \Hom(S_I, S_K).
\end{equation}
In this fixed basis the pair operators are polynomial in $m$ by~\eqref{ef} and the calculation preceding~\eqref{Ta}. For each braid, solving~\eqref{KZ} along a representative loop therefore extends its matrix holomorphically to all of $\mathcal M_F$.

\begin{lem}\label{freepoint}
At the weights
\begin{equation}\label{largepoint}
m_a=\tau, \qquad m_i=k \quad (i \in F \setminus \{a, b\}), \qquad m_b=2k-2-\sum_{i \in A'} m_i,
\end{equation}
we have $\cA(m)=\mathcal B_J$ for all sufficiently large integers $\tau$.
\end{lem}

\begin{proof}
For $\tau \ge 3k$, we have $m_b \le -k-2$, so~\eqref{freeG} holds. Let $Z$ be a tensor product of highest weight modules whose highest weights are integers summing to $D$. On $Z[r]$,
\[
C_Z=c(D-2r)+2f_Ze_Z.
\]
Thus $C_Z$ acts by $c(D-2r)$ on $Z[r]/f_ZZ[r-1]$. Since $[C_Z, f_Z]=0$, the eigenvalues of $C_Z$ are rational by induction on $r$. On $\Sing_\mu(V_{m_a} \otimes Y)$, we have
\[
\begin{aligned}
2\Omega_{ij} &=C_{\{i, j\}}-c(m_i)-c(m_j),\\
-2\sum_{j \in A' \setminus \{i\}}\Omega_{ij} &=c(m_i)+C_{A' \setminus \{i\}}-c(\mu).
\end{aligned}
\]
Hence the unscaled residues on a coordinate line have rational spectra, including at infinity. Under left multiplication, $\cA(m)$ is a $P_n$-submodule of $\End H \simeq H^{\oplus \dim H}$. The argument of Lemma~\ref{line} gives $\Omega_{ij}\cA(m) \subseteq \cA(m)$, so $\Omega_{ij}=\Omega_{ij} \cdot 1 \in \cA(m)$ for distinct $i, j \in A'$.

The $\Omega_{ij}$ with $i, j \in A''$ are independent of $\tau$. For $i \in A''$,~\eqref{Ta} gives
\[
\frac{m_i}{2}-\frac{\Omega_{ai}}{\tau}=N_i+\frac{f_i e_Y}{\tau} \longrightarrow N_i, \qquad N_i v_{\boldsymbol d}=d_i v_{\boldsymbol d}.
\]
Since $\sum_i d_i=k$, the coordinate projections are
\[
P_{\boldsymbol d}=\prod_{i \in A''} \binom{N_i}{d_i}=E_{\boldsymbol d, \boldsymbol d}.
\]
Suppose $d_j>0$ and put $\boldsymbol d'=\boldsymbol d+\boldsymbol e_i-\boldsymbol e_j$. By~\eqref{ef},
\[
P_{\boldsymbol d'}\Omega_{ij}P_{\boldsymbol d}=d_j(m_j+1-d_j)E_{\boldsymbol d', \boldsymbol d}.
\]
For example, in the $k=6$ case, a transfer from $(4, 1, 1)$ to $(3, 2, 1)$ has coefficient $-8$. A transfer from $(2, 2, 2)$ to $(1, 3, 2)$ has coefficient zero, since it would remove $1$ from the label.

For $\boldsymbol d\ne\boldsymbol c$, move units from coordinates in excess to coordinates in deficit. Along the path $\boldsymbol d_0=\boldsymbol d,\ldots,\boldsymbol d_r=\boldsymbol c$, multiply the corresponding matrices $T_s=P_{\boldsymbol d_s}\Omega_{i_sj_s}P_{\boldsymbol d_{s-1}}$ to get
\[
T_r\cdots T_1=\left(\prod_{j:d_j>c_j}\prod_{\nu=c_j+1}^{d_j}\nu(m_j+1-\nu)\right)E_{\boldsymbol c,\boldsymbol d}.
\]
A factor vanishes exactly when some $j$ satisfies $c_j<m_j+1\le d_j$. Thus by~\eqref{largepoint},
\[
T_r\cdots T_1\ne0\iff I(\boldsymbol d)\subseteq I(\boldsymbol c).
\]
For the diagonal units use $P_{\boldsymbol d}$ itself. In each formula for $E_{\boldsymbol c, \boldsymbol d}$ make the substitution
\[
N_i \longmapsto m_i/2-\Omega_{ai}/\tau
\]
in a fixed order. The resulting matrices in $\cA(m)$ converge to a basis of $\mathcal B_J$. They are therefore independent for all sufficiently large $\tau$.
\end{proof}

For $k=6$ in Section~\ref{freecollision}, the columns of~\eqref{freealgebra} have sizes given by
\[
\begin{array}{c|ccc}
|I|& 1 & 2 & 3\\ \hline
\dim S_I & 4 & 5 & 1\\
\dim B_I & 15 & 6 & 1
\end{array} \qquad
\dim \mathcal B_J=3\cdot4\cdot15+3\cdot5\cdot6+1=271.
\]
In general, put $D=\sum_{I \in \cP_J} \dim S_I \dim B_I$ and choose $m^0$ as in Lemma~\ref{freepoint}. Let $\{\rho_{m^0}(g_s)\}_{s=1}^D$ be a basis of $\mathcal B_J$. With rows indexed by $I(\boldsymbol d) \subseteq I(\boldsymbol c)$ and columns by $1 \le s \le D$, we have
\[
\delta(m)=\det\Bigl((\rho_m(g_s))_{\boldsymbol c, \boldsymbol d}\Bigr) \in \OO(\mathcal M_F), \qquad \delta(m^0)\ne0.
\]
Outside $\{\delta=0\}$ and the hyperplanes in~\eqref{freeG}, we obtain
\[
D \le \dim\cA(m) \le \dim \mathcal B_J=D.
\]

\subsection{Submodules and the lower central series}\label{freemono}

\begin{proof}[Proof of Theorem~\ref{mainE}]
Lemma~\ref{freeempty} proves~(1), and we can assume $n\ge2$, as $H=0$ and $\cP_J=\varnothing$ for $n=1$. In~\eqref{freealgebra}, the independent blocks $\End S_I$ give simplicity and distinguish the $Q_I$. The calculation in~\eqref{coordN} and~\eqref{hom1} with the blocks $\Hom(S_I, S_K)$ for $I \subsetneq K$ gives
\[
\begin{aligned}
N &=\sum_{I \in \cF} B_I=\bigoplus_{I \in \cF} S_I \quad (\cF \subseteq \cP_J\text{ upper}),\\
\End_{P_n}H &=\left\{\bigoplus_{I \in \cP_J} c_I\,1_{S_I}:c_I=c_K\text{ for }I \subseteq K\right\}.
\end{aligned}
\]
All $c_I$ equal $c_\varnothing$ if $\varnothing \in \cP_J$. Otherwise $c_I=c_{\{i\}}$ for $i \in I$, and $c_{\{i\}}=c_{\{j\}}$ along the admissible edges $ij$. This proves~(2) by taking primitive idempotents.

For~(3), let $I_0$ have cardinality $d_0$ and set
\[
\mathcal A_{I_0}=\bigoplus_{\substack{i \in J \setminus I_0\\t_{I_0+i}\ge0}}
\Hom(Q_{I_0}, Q_{I_0+i}).
\]
We apply the proof of Proposition~\ref{keep} with $Q_{I_0}, \mathcal A_{I_0}$ in place of $U_i, \mathcal A_i$. By~\eqref{freealgebra} and Lemma~\ref{radlemma},
\[
\uu B_I=\rad B_I=\bigoplus_{K \supsetneq I} S_K, \qquad
\WW Q_I=\bigoplus_{\substack{i \in J \setminus I\\I+i \in \cP_J}}Q_{I+i}.
\]
For each summand $Q_{I+i}$ on the right, the common kernel of the maps $X_{I+i, I}$, $X \in \WW$, is a proper submodule of $Q_I$, hence zero.

For distinct $j, h \in J$, the projection at $a$ in~\eqref{freeblock} commutes with $A_{jh}$. Write $Z$ for the tensor product of the two factors at $j, h$. In PBW coordinates,
\[
Z/(f_j+f_h)Z \simeq \C[t]/(t^{\ell_u}:u \in \{j, h\} \setminus I), \qquad f_j \mapsto t, \quad f_h \mapsto -t.
\]
On the class of $t^r$ the Casimir acts by $c(m_j^I+m_h^I-2r)$. As in the proof of Lemma~\ref{freepoint}, commuting the Casimir past $f_j+f_h$ gives
\[
E_I(jh) \subseteq
\left\{\frac{c(m_j^I+m_h^I-2r)-c(m_j+m_h)}{2}:
0 \le r \le t_I,\ \ r<\ell_u\ (u \in \{j, h\} \setminus I)\right\}.
\]
By $c(x)=c(-x-2)$ the three cases reduce to~\eqref{tab:spectrum}.

Now fix $K \in \cP_J$ containing $I_0$, with $d=|K|-d_0\ge2$. Choose distinct $j, h \in K \setminus I_0$ with $m_j \le m_h$ and put $S=K \setminus \{j\}$, $M_0=m_j(m_h+1)$. At most one of $j, h$ belongs to $I_0+i$. Thus, for $I_0+i \in \cP_J$,
\[
E_{I_0}(jh) \subseteq [-M_0, 0], \quad
E_{I_0+i}(jh) \subseteq (-\infty, 0], \quad
E_K(jh) \subseteq (0, \infty).
\]

For $I=S$, let $v$ be the highest tensor in the product with the factor at $a$ omitted. Since the factor at $h$ is a Verma module,
\[
(f_j+f_h)^{t_S}v \ne 0, \qquad
A_{jh}(f_j+f_h)^{t_S}v=-M_0(f_j+f_h)^{t_S}v.
\]
Thus, $-M_0 \in E_S(jh)$.

Let $g$ be the graded monodromy of the $jh$-meridian and $\lambda=\eta_{jh}q^{-M_0}$ its eigenvalue on $Q_S$. By~\eqref{meridian},
\[
\begin{aligned}
\Spec\left(\Ad g\big|_{\Hom(Q_{I_0}, Q_{I_0+i})}\right)
& \subseteq \{q^r:r \in \Z,\ r \le M_0\},\\
\Spec\left(\lambda^{-1}g\big|_{Q_K}\right)
& \subseteq \{q^r:r \in \Z,\ r>M_0\}.
\end{aligned}
\]
Here the exponents are integers because $j, h \in J$. As $q$ has infinite order,~\eqref{spectraltest} follows for $Q_{I_0}$.

This proves $Q_K \subseteq \cC_dQ_{I_0}$ by the induction in~\eqref{selector}--\eqref{bracket}, starting from $\WW Q_{I_0}$ above. On summing over the labels we get
\[
\cC_d\grH_{d_0}=\grH_{d_0+d} \qquad (d\ge1).
\]
Now $G_{d_0}=H$, so Lemma~\ref{lift} and part~(1) yield~\eqref{freecomparison}.
\end{proof}

\phantomsection

\bigskip
\noindent
{\small\scshape Beijing Institute of Mathematical Sciences and Applications, Beijing, China}

\noindent
{\small\textit{Email address:} \href{mailto:tangxinxing@bimsa.cn}{\texttt{tangxinxing@bimsa.cn}}}


\addcontentsline{toc}{section}{References}

\begin{thebibliography}{CGPV}
\small
\bibitem[BF]{BF}
P. Belkale and N. Fakhruddin,
\emph{Weights of KZ motives and quantum groups},
\arx{2610.26774}.

\bibitem[BFM]{BFM}
P. Belkale, N. Fakhruddin and S. Mukhopadhyay,
\emph{Motivic factorisation of KZ local systems and deformations of
representation and fusion rings}, \arx{2309.16993}.

\bibitem[CV]{CV}
D. C. Cohen and A. N. Varchenko,
\emph{Resonant local systems on complements of discriminantal
arrangements and $\mathfrak{sl}_2$ representations},
Geom. Dedicata \textbf{101} (2003), 217--234.
\arx{math/0211253}.

\bibitem[CGPV]{Racah}
N. Cramp\'e, J. Gaboriaud, L. Poulain d'Andecy and L. Vinet,
\emph{Racah algebras, the centralizer $Z_n(\mathfrak{sl}_2)$ and its
Hilbert--Poincar\'e series}, \arx{2105.01086}.

\bibitem[DCP]{DCP}
C. De Concini and C. Procesi,
\emph{Wonderful models of subspace arrangements},
Selecta Math. (N.S.) \textbf{1} (1995), 459--494.

\bibitem[Del]{DelRS}
P. Deligne, \emph{\'Equations diff\'erentielles \`a points singuliers r\'eguliers},
Lecture Notes in Math. \textbf{163}, Springer, Berlin, 1970.

\bibitem[Del2]{Del}
P. Deligne, \emph{Th\'eorie de Hodge II},
Publ. Math. IH\'ES \textbf{40} (1971), 5--57.

\bibitem[FSV]{FSV}
M. Falk, V. Schechtman and A. Varchenko,
\emph{BGG resolutions via configuration spaces},
J. \'Ec. polytech. Math. \textbf{1} (2014), 225--245.
\arx{1309.7811}.

\bibitem[JK]{JK}
C. Jackson and T. Kerler,
\emph{The Lawrence--Krammer--Bigelow representations of the braid
groups via quantum $\mathrm{SL}_2$}, \arx{0912.2114}.

\bibitem[KZ]{KZ}
V. G. Knizhnik and A. B. Zamolodchikov,
\emph{Current algebra and Wess--Zumino model in two dimensions},
Nuclear Phys. B \textbf{247} (1984), 83--103.

\bibitem[LTV]{LTV}
A. Lacabanne, D. Tubbenhauer and P. Vaz,
\emph{Verma Howe duality and LKB representations},
New York J. Math. \textbf{31} (2025), 1507--1542.
\arx{2207.09124}.

\bibitem[Mar]{Martel}
J. Martel,
\emph{A homological model for $U_q \mathfrak{sl}(2)$ Verma-modules
and their braid representations}, \arx{2002.08785}.

\bibitem[Mil]{Milne}
J. S. Milne,
\emph{Algebraic groups: the theory of group schemes of finite type over a field},
Cambridge Studies in Advanced Mathematics \textbf{170},
Cambridge University Press, Cambridge, 2022.

\bibitem[SchV]{SchV}
I. Scherbak and A. Varchenko,
\emph{Critical points of functions, $\mathfrak{sl}_2$ representations,
and Fuchsian differential equations with only univalued solutions},
Mosc. Math. J. \textbf{3} (2003), 621--645.
\arx{math/0112269}.

\bibitem[STV]{STV}
V. Schechtman, H. Terao and A. Varchenko,
\emph{Local systems over complements of hyperplanes and the
Kac--Kazhdan conditions for singular vectors},
J. Pure Appl. Algebra \textbf{100} (1995), 93--102.
\arx{hep-th/9411083}.

\bibitem[SV]{SV}
V. Schechtman and A. Varchenko,
\emph{Arrangements of hyperplanes and Lie algebra homology},
Invent. Math. \textbf{106} (1991), 139--194.

\bibitem[SV2]{DSV}
V. Schechtman and A. Varchenko, \emph{Derived KZ equations},
\arx{2012.02585}.

\bibitem[Tim]{Tim}
K. Timmerscheidt, \emph{Mixed Hodge theory for unitary local systems},
J. Reine Angew. Math. \textbf{379} (1987), 152--171.
\end{thebibliography}
\end{document}